\documentclass[11pt,letterpaper]{article}
\usepackage[margin=1in]{geometry}
\usepackage{amsmath,amssymb,amsfonts,graphicx,booktabs,float}
\usepackage{setspace}
\usepackage[authoryear,round,semicolon]{natbib}
\setcitestyle{aysep={}}
\usepackage{xurl}
\usepackage[hidelinks]{hyperref}
\usepackage{caption}
\usepackage{array}
\usepackage{ifthen}
\usepackage{microtype}
\graphicspath{{figures/}}

\newcommand{\Prob}{\mathbb{P}}

\newcommand{\paperfigure}[2][]{\includegraphics[#1]{#2}}

\floatstyle{ruled}
\newfloat{algorithm}{tbp}{loa}
\floatname{algorithm}{Algorithm}
\restylefloat{algorithm}
\begin{document}
\title{Reinforcement Learning for Multitype Epidemic Control}
\author{Giacomo Iannucci$^{1,*}$, Petros Barmpounakis$^{2}$,\\ Alexandros Beskos$^{1}$, Nikolaos Demiris$^{3}$}
\date{\small $^1$Department of Statistical Science, UCL,\\ Torrington Place, London WC1E 7HB, United Kingdom\\
$^2$Department of Oncology, University of Cambridge, Hills Road,\\ Cambridge CB2 0QQ, United Kingdom\\
$^3$Department of Statistics, Athens University of Economics and Business,\\ Patission 76, Athens 10434, Greece\\
$^*$Corresponding author: \href{mailto:giacomo.iannucci.20@ucl.ac.uk}{giacomo.iannucci.20@ucl.ac.uk}}

\maketitle

\begin{abstract}
\normalsize
Pandemic preparedness requires tools for optimally
deploying mitigation measures. We investigate whether
adaptive non-pharmaceutical interventions could have
reduced the health burden of COVID-19 in England,
Belgium and California without exceeding the social
contact cost of historical government responses. We combine stochastic age-structured epidemic models and country-specific contact reconstructions with sequential particle filtering and receding-horizon reinforcement learning. Intervention decisions are informed by uncertainty about the latent epidemic state, while social expenditure is balanced against the cost of reconstructed government policies. In counterfactual simulations, the selected policies
reduce mortality by 25.9\% in England, 11.8\% in Belgium
and 10.1\% in California relative to deaths under the
respective historical government interventions. The corresponding reductions in intensive-care burden are 30.8\%, 35.3\% and 8.9\%, respectively. These improvements are achieved with social costs of 24.71 versus 25.06 contact-loss days in England, 61.52 versus 61.71 in Belgium and 44.28 versus 44.35 in California. The findings suggest that adapting the timing and age-specific intensity of interventions could substantially improve epidemic outcomes at comparable aggregate social contact cost. Such conclusions remain conditional on the calibrated epidemic models, the reconstruction of historical interventions and the ability to implement amended policies in practice.
\end{abstract}

\section{Introduction}\label{sec:introduction}

Non-pharmaceutical interventions (NPIs) are central to epidemic responses, particularly when effective pharmaceutical treatments or vaccines are unavailable. During the COVID-19 pandemic, governments introduced measures ranging from testing and face masks to restrictions on social gatherings, school closures and nationwide lockdowns. Although effective in limiting SARS-CoV-2 transmission \citep{Flaxman2020,Brauner2021}, these interventions imposed considerable economic and social costs, disrupting employment, education and everyday social interactions. Governments therefore faced a dynamic policy problem: adjusting the timing and intensity of interventions as epidemic conditions changed, while balancing public health benefits against social and economic costs.

Epidemiological models relating policy decisions to disease transmission and burden provide a basis for evaluating alternative interventions. Estimation of age-structured epidemic models from case data is generally challenging \citep{Britton1998}. Recent methods address these difficulties using contact matrices, which represent (static) interactions between population groups \citep{Mossong2008}. Empirical surveys, such as CoMix, capture temporal changes in these interactions during the COVID-19 pandemic \citep{Coletti2020,Verelst2021}, supporting the evaluation of age-specific intervention strategies.

Mathematical optimisation approaches to epidemic control balance epidemiological outcomes against intervention costs. \citet{Acemoglu2021} demonstrated the potential advantages of targeted lockdowns accounting for age-specific risks, while \citet{Kohler2021} investigated robust model predictive control for adapting COVID-19 interventions as new information becomes available.

Reinforcement learning (RL) is particularly suited to sequential decision-making, enabling an agent to learn policies that maximise expected cumulative rewards through repeated interactions with an environment \citep{SuttonBarto2018}. This accommodates delayed intervention effects and evolving epidemic conditions. \citet{KhatamiGopalappa2023} applied deep RL to infectious disease control across multiple jurisdictions, while \citet{Janko2023} investigated artificial intelligence methods for optimising NPIs. For Belgium, \citet{Reymond2024} employed multi-objective RL based on Pareto Conditioned Networks to explore trade-offs between hospitalisations and reductions in social contacts.

A statistical challenge in epidemic control is that the underlying epidemic state is only partially observed. Reported cases capture a fraction of infections and are affected by reporting delays and changes in testing practices \citep{Gostic2020,Birrell2026}, while hospital admissions and deaths reflect infections acquired earlier in time. Sequential statistical inference addresses this uncertainty by updating estimates of the latent epidemic state as observations become available. Particle filtering is particularly useful for nonlinear stochastic epidemic models whose filtering distributions are analytically intractable \citep{DoucetJohansen2011}. Reliable decisions nevertheless depend on model adequacy, making calibration and predictive validation essential.

Many optimisation approaches balance health outcomes and intervention costs through objective-function weights, which can be difficult to interpret in terms of the overall restrictions society can sustain. Alternatively, cumulative intervention expenditure can be explicitly constrained, as in constrained Markov decision processes \citep{Altman1999}. Under partial observation, this leads to a constrained partially observable Markov decision process \citep{Isom2008}, where the objective is to minimise expected health burden subject to a specified social-cost budget. This budget provides an interpretable reference for policy comparison, although the cost function does not capture the full economic and welfare consequences of restrictions.

Building on previous work on reinforcement learning for epidemic control \citep{Iannucci2025}, we investigate budget-constrained intervention policies through a retrospective analysis of COVID-19 in England, Belgium and California. We use an age-structured stochastic epidemic model incorporating interventions through changes in social contacts. The model is calibrated against historical surveillance observations, with government interventions reconstructed from contact information to account for behaviour under existing restrictions. Model adequacy is assessed through surveillance data and sequential filtering diagnostics.

At successive decision points, the RL agent selects age-specific intervention intensities subject to a social-cost budget comparable to the estimated cost of historical government interventions. Through counterfactual simulations, we assess whether alternative strategies could have reduced health burden at comparable social costs. The three applications allow us to examine how conclusions depend on epidemiological conditions and historical interventions, and assess the potential of RL as a decision-support tool for future epidemic outbreaks.

% =========================================================
% 2. DATA AND HISTORICAL INTERVENTIONS
% =========================================================
\section{Data and Actual Interventions}
\label{sec:data}
\subsection{Epidemiological Surveillance Data}

We examine COVID-19 in England, Belgium and California during autumn and winter 2020--2021. The control period spans 12 October 2020--15 January 2021 in England and Belgium and extends to 17 January in California, with evaluation until 12 March and 28 February 2021, respectively.

For England, age-specific daily confirmed cases are derived from cumulative counts in COVerAGE-DB \citep{RiffeAcosta2021}; age-specific hospital admissions and inpatient diagnoses, and ICU mechanical-ventilation occupancy, come from NHS England \citep{NHSEnglandHospital2020}. Belgian cases, hospital admissions and ICU occupancy come from Sciensano \citep{SciensanoOpenData2020} (1 September--31 January). California cases, hospital and ICU occupancy and event-date deaths come from CDPH \citep{CDPHCasesDemographics,CDPHHospitalData,CDPHCasesDeaths}, and admissions from HHS \citep{HHSHospitalCapacity}; filtering covers September--February. Population sources are ONS, Eurostat and the US Census Bureau \citep{ONS2021Population,EurostatPopulation2020,USCensusCA2020}. Model age groups are 0--44, 45--64 and 65+ in England and Belgium, and 0--49, 50--64 and 65+ in California.

\subsection{Contact Matrices and Government Interventions}
\label{sec:baseline}

England introduced local tiers in October, followed by
a national lockdown in November \citep{UKGovernmentNov2020},
renewed tiers in December and a third lockdown in January.
Belgium tightened gathering restrictions and closed
hospitality in October, followed by a November lockdown
\citep{BelgiumNovember2020} and partial reopening
in November and December.
California tightened county-tier restrictions in November
and introduced a regional stay-at-home order in December
\citep{CaliforniaRegionalStayHome2020}, lifted on 25 January.

Age-specific contact matrices are informed by POLYMOD
and demographic projections \citep{Mossong2008,Prem2021}.
For England, we use the CoMix matrices of
\citet{MundayCoMix2021}, with the autumn school-term
contact pattern as reference. For Belgium, we combine
CoMix \citep{Coletti2020,Verelst2021} with the
time-varying reconstructions of \citet{Chatzilena2026}
and ECDC intervention information
\citep{ECDCContactPatterns,ECDCResponseMeasures2022}.
For California, we combine the state-specific synthetic
pre-pandemic contact matrices of \citet{Mistry2021}
with documented government restrictions to reconstruct
age-specific contact multipliers.
Further details on intervention reconstruction and
supporting government records are provided in
Section~D.1 of the supplementary material.
The resulting intervention sequences quantify
the cumulative social contact costs incurred
by the respective governments.

\section{Stochastic Epidemic Model and Sequential Inference}
\label{sec:model}
\subsection{Age-Structured Epidemic Model}

We model COVID-19 in England, Belgium and California using a multi-type epidemic model with time-varying transmission rates, following \citet{Bouranis2026}. We extend this framework to include hospitalisation and intensive-care pathways and incorporate NPIs through changes in social contacts. The transmission structure and dynamics are shared across the three settings, while contact matrices, calibrated initial transmission levels, clinical parameters and observation models are country-specific.

For age group $g$ on day $t$, the epidemic state is
\begin{equation}
X_{g,t}=
\left(
S_{g,t},E_{1,g,t},E_{2,g,t},
I_{1,g,t},I_{2,g,t},H_{g,t},U_{g,t},R_{g,t}
\right),
\label{eq:epi_state}
\end{equation}
where $S$ denotes susceptible individuals, $E_1$ and $E_2$ successive exposed stages, and $I_1$ and $I_2$ successive infectious stages, inducing Erlang-distributed exposure and infectious periods \citep{Wearing2005}. The compartments $H$ and $U$ represent hospitalised and intensive-care patients, respectively, and $R$ contains recovered and deceased individuals. We assume no return from $R$ to $S$ during the study period, precluding reinfection and waning immunity, as is typical in compartmental SARS-CoV-2 models over limited time-horizons \citep{Gurevich2022}.

Deaths may occur upon leaving $I_2$ without hospitalisation, $H$ without intensive-care admission, or $U$, with age- and pathway-specific mortality probabilities \citep{BalabdaouiMohr2020,Knock2021}. Deaths are recorded through a cumulative mortality counter, with deceased individuals remaining in $R$. Compartmental transitions and mortality flows are detailed in Sections~A.3 and~A.4 of the supplementary material, respectively.

Figure~\ref{fig:compartment_flow} summarises the epidemic transitions and their links to surveillance observations.

\begin{figure}[!htbp]
\centering
\includegraphics[width=.98\linewidth]
{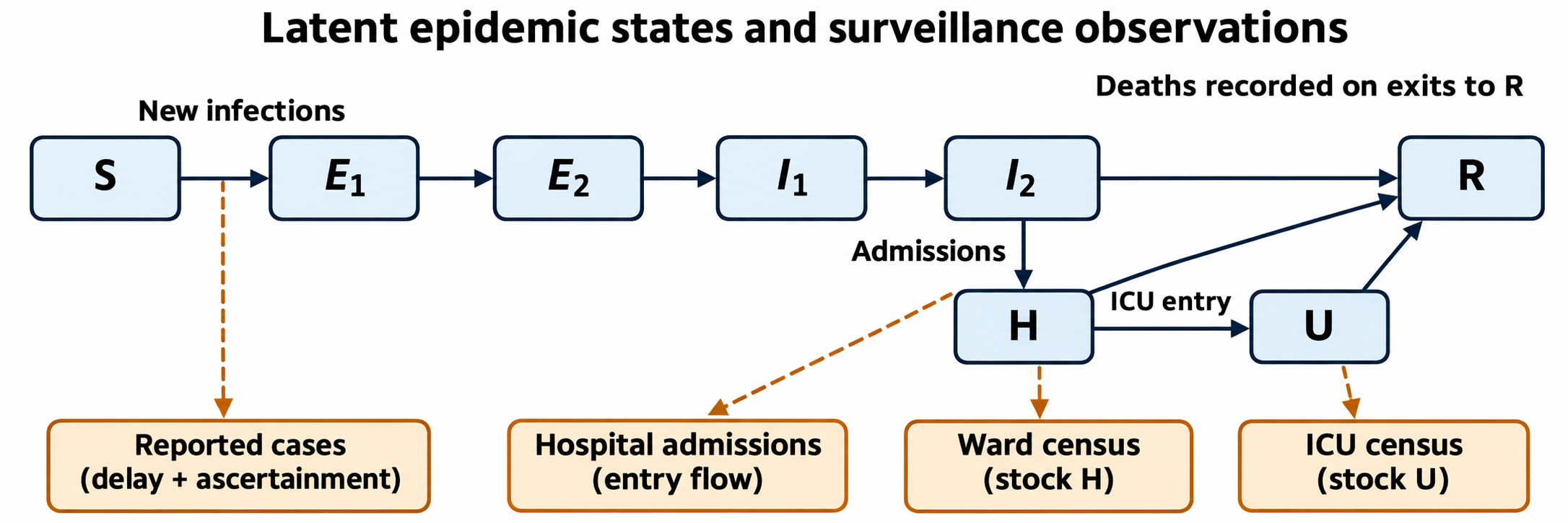}
\caption{Compartmental transitions within an age group
(solid arrows) and links to surveillance observations
(dashed arrows).}
\label{fig:compartment_flow}
\end{figure}

NPIs are represented by an age-specific intervention vector
$a_t=(a_{1,t},a_{2,t},a_{3,t})$, with $0<a_{g,t}\leq 1$,
which scales non-household contacts without directly
modifying epidemiological or clinical transition parameters.
Let $C^H$ and $C^{NH}$ denote the household and non-household components of the country-specific reference contact matrix. Under intervention $a_t$,
\begin{equation}
C_t(a_t)
=
C^H+D(a_t)C^{NH}D(a_t),
\qquad
D(a_t)=
\operatorname{diag}
\left(
\sqrt{a_{1,t}},
\sqrt{a_{2,t}},
\sqrt{a_{3,t}}
\right).
\label{eq:epi_contact}
\end{equation}

Household contacts remain unchanged, while non-household contacts between groups $g$ and $h$ are scaled by $\sqrt{a_{g,t}a_{h,t}}$. This symmetric scaling preserves demographic contact reciprocity whenever it holds for the reference matrices. Multipliers equal to one retain reference contact levels, while smaller values reduce contact activity. The contact matrix decomposition is described in Section~A.1 of the supplementary material.

Estimating separate contact matrices for every possible intervention is impractical because historical observations do not identify mixing under unobserved interventions. The multiplier structure provides a parsimonious mapping from interventions to contact rates. 

The force of infection for an individual in age group $g$ is
\begin{equation}
\lambda_{g,t}^{\mathrm{inf}}
=
q_{g,t}
\sum_{h=1}^{3}
C_{gh,t}(a_t)
\frac{I_{1,h,t}+\xi I_{2,h,t}}{N_h},
\label{eq:epi_force}
\end{equation}
where $N_h$ is the population size of group $h$, $\xi$ is the relative infectiousness of the second infectious stage and $q_{g,t}$ is the age-specific transmission intensity.
Hence, the probability of infection during the following day is
$p_{g,t}^{\mathrm{inf}}=1-\exp(-\lambda_{g,t}^{\mathrm{inf}})$; and the number of new infections is generated through
\begin{equation}
F^{SE}_{g,t}
\mid X_t,q_t,a_t
\sim
\operatorname{Bin}
\left(
S_{g,t},
p_{g,t}^{\mathrm{inf}}
\right).
\label{eq:epi_new_infections}
\end{equation}
Here, $X_t=(X_{1,t},X_{2,t},X_{3,t})$ is the complete epidemic state. Newly infected individuals enter $E_1$ before progressing through subsequent compartments, with age-specific probabilities governing hospitalisation, intensive-care admission and mortality.
Unlike the approach of \citet{Iannucci2025}, we separate the time-varying transmission intensity $q_{g,t}$ from the intervention-dependent contact matrix to represent contact reductions explicitly. This is a modelling assumption rather than a claim of independent identification from case data alone.

Following \citet{BouranisExchangeable2025}, we adopt a hierarchical transmission structure, modelling log-transmission intensities as a multivariate random walk to capture temporal variation not explained by social contacts. Writing
$\boldsymbol r_t=
(\log q_{1,t},\log q_{2,t},\log q_{3,t})^\top$,
we specify
\begin{equation}
\boldsymbol r_{t+1}
=
\boldsymbol r_t+
\boldsymbol\varepsilon_{t+1},
\qquad
\boldsymbol\varepsilon_{t+1}
\sim\mathcal N_3
(\boldsymbol 0,\Sigma_q),
\label{eq:epi_q_dynamics}
\end{equation}
where $\Sigma_q$ is the covariance matrix of daily transmission innovations. The logarithmic transformation ensures positive transmission intensities.

The same stochastic specification is adopted in England, Belgium and California. Each age-specific log-transmission intensity comprises a common component representing population-wide fluctuations and an age-specific deviation. This induces correlation between transmission innovations across age groups while allowing distinct transmission intensities. Further details on the stochastic transmission process are provided in Section~A.2 of the supplementary material.

\subsection{Observation Model and Parameter Estimation}

The epidemic state $X_t$ is not directly observed.
Inference relies on confirmed cases and clinical
surveillance data (Section~\ref{sec:data}).
Clinical observations comprise age-specific hospital
admissions and national ICU mechanical-ventilation
occupancy in England, total hospital admissions and
ICU occupancy in Belgium, and total hospital
admissions, non-ICU hospital occupancy and ICU
occupancy in California.

To account for delayed observations, we define
the augmented latent state
\begin{equation}
Z_t=(X_t,\boldsymbol q_t,
\boldsymbol\rho_t,\mathcal M_t),
\label{eq:epi_augmented_state}
\end{equation}
where $\boldsymbol q_t$ contains the transmission
intensities defined in Section~3.1,
$\boldsymbol\rho_t$ the age-specific fractions
of infections recorded as confirmed cases and
$\mathcal M_t$ the infection and clinical histories
required by the observation model.

Conditional on $Z_t$, the expected number of
confirmed cases in surveillance age group $r$
on day $t$ is
\begin{equation}
m^C_{r,t}
=
d^C_{r,w(t)}\rho_{r,t}
\sum_{\ell=0}^{28}
p^C_\ell F^{SE}_{r,t-\ell}.
\label{eq:epi_case_observation_mean}
\end{equation}
Here, $F^{SE}_{r,t-\ell}$ denotes new infections
occurring $\ell$ days before day $t$, and
$p^C_\ell$ the probability of an infection-to-confirmation
delay of $\ell$ days, conditional on confirmation.
These probabilities are obtained from a discretised
Gamma distribution, accommodating positive,
right-skewed reporting delays \citep{Plank2025},
with remaining probability mass assigned to
the final lag of 28 days.

The case-ascertainment fraction $\rho_{r,t}$
varies over time to reflect changes in testing
and surveillance practices. The reporting
multipliers $d^C_{r,w(t)}$, where
$w(t)\in\{1,\ldots,7\}$ denotes the day of the week,
capture systematic weekday effects. They are
estimated during initial calibration, normalised
to preserve average weekly reporting and
subsequently held fixed.
This formulation accounts for delayed and incomplete
case ascertainment, consistent with established
epidemiological observation models
\citep{Brauner2021,Gostic2020}.
Confirmed cases follow negative-binomial
observation distributions to account for
overdispersion relative to a Poisson model.

Hospital admissions are linked to transitions
from $I_2$ to $H$, while critical-care observations
are related to latent ICU occupancy $U$.
Progression through the exposed and infectious
compartments already accounts for infection-to-hospitalisation
delays, requiring no additional biological delay.
Probabilistic observation distributions account for
discrepancies between latent clinical quantities
and surveillance records.
Further details on the observation models and
the dynamics of $\rho_{g,t}$ are provided in
Section~B.1 of the supplementary material.

\paragraph{Parameter Estimation and Calibration.}
Compartmental progression rates are motivated
by established epidemic models
\citep{Wearing2005,Bouranis2026}, while age-specific
clinical probabilities and residence times are
informed by COVID-19 clinical progression estimates
\citep{Knock2021}. Selected transmission, clinical
and observation parameters are calibrated against
country-specific surveillance data.

Exact maximum-likelihood estimation requires
integration over unobserved stochastic epidemic
trajectories \citep{Breto2009}.
Similarly, expectation--maximisation requires
expectations under the smoothing distribution.
Both are computationally demanding for our
nonlinear, high-dimensional epidemic model.

The theoretical foundations of large-population
deterministic approximations to stochastic epidemic
processes were established by
\citet{Kurtz1970}; see also
\citet{AnderssonBritton2000}.
Such approximations have been used for epidemic
model inference, including recent work by
\citet{Whitehouse2023,Rimella2026}.
We therefore adopt a deterministic-trajectory
approximate likelihood, replacing stochastic
compartmental transitions by their conditional
expectations during parameter estimation.
This is particularly appealing for large populations,
where individual-level transition fluctuations
are relatively small compared with overall
epidemic dynamics.

For each candidate parameter vector
$\boldsymbol\vartheta$, we propagate the
deterministic epidemic trajectory under
reconstructed historical interventions and
compare predicted surveillance quantities
$\widetilde m_{k,t}(\boldsymbol\vartheta)$
with observations $Y_{k,t}$ using a
negative-binomial observation likelihood.
Writing $\widetilde\ell(\boldsymbol\vartheta)$
for the resulting approximate log-likelihood,
we estimate
\begin{equation}
\widehat{\boldsymbol\vartheta}
=
\arg\min_{\boldsymbol\vartheta}
\left\{
-\widetilde\ell(\boldsymbol\vartheta)
+\mathcal P(\boldsymbol\vartheta)
\right\},
\label{eq:epi_calibration}
\end{equation}
where $\mathcal P(\boldsymbol\vartheta)$ is a
ridge-type regularisation penalty, introduced
where necessary to stabilise estimation and
reduce overfitting.

For England, Belgium and California, initial
calibration uses observations preceding the first
intervention decision, while subsequent recalibration
incorporates additional surveillance observations.
Details on the approximate likelihood, regularisation,
numerical estimation, calibration periods and
parameter updates are provided in
Sections~B.2--B.4 of the supplementary material.
\subsection{Sequential State Inference via Particle Filtering}

Calibrated parameters are held fixed between
scheduled recalibrations (Section~3.2).
A bootstrap particle filter sequentially infers
the latent epidemic state from surveillance
observations \citep{DoucetJohansen2011}.
Unlike the deterministic approximation used
for parameter estimation, the filter restores
stochastic epidemic dynamics and uses the full
observation models described in Section~B.1
of the supplementary material.

Writing $\mathbf Y_{1:t}$ for surveillance
observations available up to day $t$, the
filtering distribution is
\begin{equation}
b_t(dz)
=
\mathbb P_{\widehat{\boldsymbol\vartheta}}
\left(
Z_t\in dz\mid
\mathbf Y_{1:t},a_{0:t-1}
\right),
\label{eq:epi_filter_target}
\end{equation}
where $a_{0:t-1}$ denotes past interventions
and $\widehat{\boldsymbol\vartheta}$ the
calibrated model parameters.

\begin{figure}[!htbp]
\centering
\paperfigure[
width=.88\linewidth,
height=.38\textheight,
keepaspectratio
]{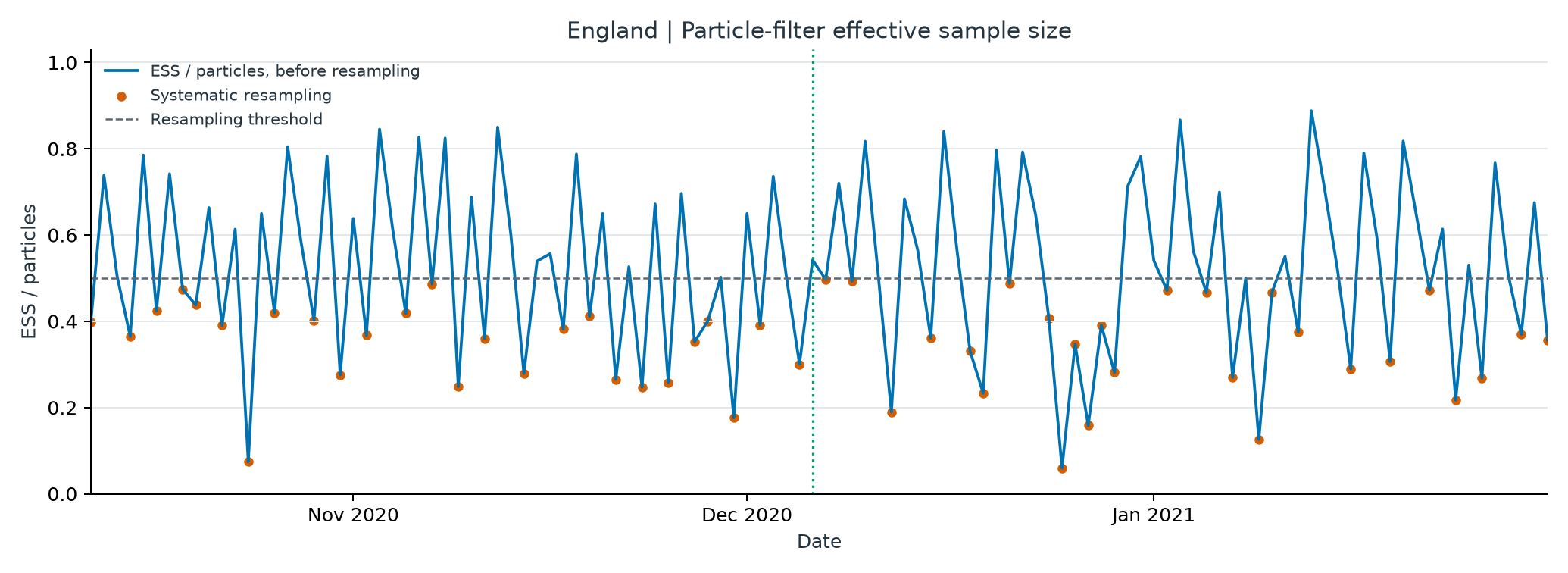}

\caption{England: daily effective sample size
(ESS), normalised by the number of particles,
before resampling. The dashed horizontal line
indicates the resampling threshold of 0.5,
while orange markers identify days on which
systematic resampling is performed.}
\label{fig:pf_ess_england}
\end{figure}

Particles are propagated through the stochastic
epidemic model and weighted using incoming
surveillance observations. Systematic resampling
is performed when the normalised effective
sample size (ESS) falls below 0.5 to mitigate
particle degeneracy.
Figure~\ref{fig:pf_ess_england} shows the daily
normalised ESS before resampling for England.
Despite substantial fluctuations and occasional
low values, no sustained collapse of particle
weights occurs, suggesting that particle
degeneracy remains manageable under the
adopted resampling scheme.

The complete filtering algorithm is described in
Section~C.1 of the supplementary material.

\section{Budget-Constrained Counterfactual Epidemic Control}
\label{sec:design}
\label{sec:planning}

\subsection{Counterfactual Decision-Making under Partial Observation}

We use the stochastic epidemic and observation models
in Section~\ref{sec:model} as a generative environment
for counterfactual intervention analysis.
Interventions affect both the latent epidemic trajectory
and the surveillance information subsequently available
to the decision maker.

We formulate epidemic control as a partially observable
Markov decision process (POMDP) \citep{Kaelbling1998}.
The belief state $b_t$, defined in
Equation~\ref{eq:epi_filter_target}, represents
uncertainty about $Z_t$ conditional on past observations
and interventions. Together with decision time and
remaining budget, it informs action selection and
future reward evaluation without retaining the
entire observation history.
Since the exact filtering distribution is
computationally intractable for our nonlinear,
high-dimensional model, we approximate it using
the particle filter described in Section~3.3.
The finite-dimensional belief representation
used for learning is detailed in Section~D.2
of the supplementary material.

The intervention horizon comprises seven decision periods
of up to 14 days, beginning on 12 October 2020.
At each decision, the agent selects age-specific
contact multipliers from
\begin{equation}
\mathcal A
=
\{0.2,0.4,0.7,1.0\}^{3},
\qquad |\mathcal A|=64.
\label{eq:rl_actions}
\end{equation}
Lower multipliers impose stronger reductions
in non-household contacts (Section~3.1).
This discrete action space provides interpretable
intervention intensities and age-specific flexibility,
while avoiding continuous optimisation.
Nevertheless, seven decision periods admit
$64^7 \approx 4.4\times 10^{12}$ possible
intervention sequences, making exhaustive
stochastic evaluation computationally prohibitive.
RL provides a tractable approximation by learning
action values from simulated trajectories and
adapting decisions to incoming surveillance information.

At each decision time $t_j$, the agent uses its
current belief to simulate future epidemic and
surveillance trajectories under alternative
interventions, supporting action learning and
evaluation. Implementation details are provided
in Section~D.2 of the supplementary material.
The selected intervention is implemented in the
counterfactual environment, generating new surveillance
observations that are assimilated sequentially by
the particle filter. Planning then resumes at the
next decision point using the updated belief.
The complete procedure is described in Section~4.4.

\subsection{Health Objective and Social Cost Budget Selection}

We measure epidemic health burden through cumulative
deaths and ICU patient-days, obtained by summing
daily ICU occupancy over the evaluation period.
Unlike peak occupancy, ICU patient-days capture
both the magnitude and duration of intensive-care demand.

Let $D^\pi$ and $U^\pi$ denote cumulative deaths
and ICU patient-days under policy $\pi$, respectively.
The overall health burden is
\begin{equation}
\mathcal H^\pi
=
\alpha\frac{D^\pi}{D^G}
+
(1-\alpha)\frac{U^\pi}{U^G},
\label{eq:rl_health_loss}
\end{equation}
where $D^G$ and $U^G$ are the government reference
values for mortality and intensive-care burden,
obtained from historical observations and the
corresponding government-policy simulations.
Normalisation places both quantities on comparable
scales, while $\alpha\in[0,1]$ determines their
relative importance. We set $\alpha=0.5$ throughout.

Historical government interventions are represented
by continuous age-specific contact multipliers,
reconstructed from contact information and documented
restrictions (Section~\ref{sec:baseline} and Section~D.1
of the supplementary material).
Unlike government interventions, RL actions are
selected from the discrete action space defined in
Equation~\ref{eq:rl_actions}.
Table~\ref{tab:government_actions} reports the historical
interventions, with multipliers ordered by increasing
age (Section~2.1).

\begin{table}[!htbp]
\centering
\small
\caption{Historical government restrictions and corresponding
age-specific contact multipliers in England, Belgium and
California.}
\label{tab:government_actions}
\label{tab:england_government_actions}
\label{tab:belgium_government_actions}
\label{tab:california_government_actions}
\begin{tabular}{@{}p{0.21\linewidth}
                   p{0.46\linewidth}
                   p{0.26\linewidth}@{}}
\toprule
Period & Government restrictions & Contact multipliers\\
\midrule
\multicolumn{3}{@{}l}{\textit{England}}\\
12 Oct--4 Nov
& Local tiers; schools open
& $(0.878,0.927,0.868)$\\
5 Nov--2 Dec
& Second national lockdown; schools open
& $(0.612,0.607,0.269)$\\
3--19 Dec
& Strengthened regional tiers
& $(0.753,0.881,0.892)$\\
20 Dec--5 Jan
& Stronger restrictions; Christmas school holidays
& $(0.056,0.785,0.526)$\\
6--15 Jan
& Third national lockdown; school closures
& $(0.059,0.786,0.248)$\\
\midrule
\multicolumn{3}{@{}l}{\textit{Belgium}}\\
12--18 Oct
& Gathering and social-contact restrictions
& $(0.182,0.269,0.541)$\\
19 Oct--1 Nov
& Hospitality closures, curfew and tighter contact restrictions
& $(0.179,0.271,0.513)$\\
2--15 Nov
& Stronger lockdown; non-essential retail closures
& $(0.156,0.277,0.467)$\\
16--30 Nov
& Schools reopened; restrictions continued
& $(0.277,0.340,0.531)$\\
1 Dec--15 Jan
& Non-essential retail reopened; hospitality restrictions continued
& $(0.322,0.251,0.420)$\\
\midrule
\multicolumn{3}{@{}l}{\textit{California}}\\
12 Oct--16 Nov
& County tiers; partial reopening
& $(0.540,0.420,0.378)$\\
17--20 Nov
& Emergency brake; tighter restrictions
& $(0.430,0.345,0.294)$\\
21 Nov--6 Dec
& Curfew and gathering restrictions
& $(0.348,0.263,0.244)$\\
7 Dec--15 Jan
& Regional stay-at-home order; business closures
& $(0.238,0.182,0.170)$\\
16--17 Jan
& Regional lockdown continued
& $(0.240,0.172,0.184)$\\
\bottomrule
\end{tabular}
\end{table}

We measure daily social cost as the fraction
of population-weighted reference contacts removed:
\begin{equation}
L(a_t)
=
\frac{
\sum_{g,h}N_g
\left[C^0_{gh}-C_{gh,t}(a_t)\right]
}{
\sum_{g,h}N_g C^0_{gh}
},
\label{eq:rl_social_cost}
\end{equation}
where $C^0$ is the country-specific reference
contact matrix. Cumulative social cost under
policy $\pi$ is
\begin{equation}
\mathcal S^\pi
=
\sum_t L(a_t^\pi),
\label{eq:rl_cumulative_social_cost}
\end{equation}
where $a_t^\pi$ is the intervention selected
under $\pi$ on day $t$, and the sum extends
over the intervention period.
Cost is expressed in \emph{contact-loss days},
with one unit equivalent to removing all
reference contacts for one day.
This is a reference unit rather than a feasible
daily intervention, since household contacts
remain unchanged.

For a fair comparison, the RL social-cost
budget equals the cost incurred under the
historical government response. For each country $c$, the government budget is
$B_c=\sum_t L(a_t^G)$,
where $a_t^G$ denotes the historical government
intervention and the sum covers the intervention
period. The resulting budgets are $B_{\mathrm{ENG}}=25.0645$,
$B_{\mathrm{BEL}}=61.7136$ and $B_{\mathrm{CA}}=44.3473$
contact-loss days.
Partial observability and the social-cost
constraint lead to a constrained partially
observable Markov decision process (CPOMDP)
\citep{Isom2008}, formulated in the
following subsection.
\subsection{Constrained Belief-State Optimisation}

We seek an intervention policy minimising expected
health burden subject to the reconstructed
government social-cost budget. The constrained
POMDP is
\begin{equation}
\begin{aligned}
\min_{\pi}\quad&
\mathbb E^\pi[\mathcal H^\pi],\\
\text{subject to}\quad&
\mathbb E^\pi[\mathcal S^\pi]
\leq B_c.
\end{aligned}
\label{eq:rl_constrained_pomdp}
\end{equation}
Expectations are taken over epidemic trajectories
and surveillance observations generated under
each policy. Although individual intervention
costs are deterministic, cumulative expenditure
is random under adaptive policies because future
actions depend on incoming observations.

Alternatively, one could impose a chance constraint,
$\Prob^\pi(\mathcal S^\pi\leq B_c)\geq1-\epsilon$,
which limits the probability of exceeding the budget
to a specified tolerance $\epsilon$.

We address the constraint using a Lagrangian
formulation \citep{Altman1999}, with non-negative
multiplier $\lambda$ and penalised objective
\begin{equation}
\mathcal L(\pi,\lambda)
=
\mathbb E^\pi
\left[
\mathcal H^\pi
+
\lambda\left(
\frac{\mathcal S^\pi}{B_c}-1
\right)
\right].
\label{eq:rl_lagrangian}
\end{equation}
For fixed $\lambda$, minimising $\mathcal L$
balances expected health outcomes against social
costs, with larger multipliers favouring less
restrictive interventions.

We alternate between policy optimisation for
fixed $\lambda$ and multiplier updates using
a dual subgradient method
\citep{Altman1999,Borkar2005}:
\begin{equation}
\lambda_{k+1}
=
\max\left\{
0,\,
\lambda_k
+
\eta_k
\left(
\frac{
\widehat{\mathbb E}[\mathcal S^{\pi_k}]
}{B_c}
-1
\right)
\right\},
\label{eq:rl_dual_update}
\end{equation}
where $\pi_k$ is the policy learned at iteration $k$,
$\eta_k$ is a decreasing step size, and
$\widehat{\mathbb E}[\mathcal S^{\pi_k}]$
is the Monte Carlo estimate of expected social
expenditure in Equation~\ref{eq:rl_constrained_pomdp}.
Expenditure above the government budget increases
the multiplier, while expenditure below it decreases
the multiplier. Re-optimising the policy under
each updated multiplier adjusts expected expenditure
towards the government social-cost budget.

\subsection{Receding-Horizon Reinforcement Learning}

We address the constrained POMDP using Double Deep
Q-learning (DDQN), which mitigates action-value
overestimation by separating action selection from
value evaluation \citep{VanHasselt2016}.
Following \citet{Iannucci2025}, we adopt Q-learning
rather than policy gradients, extending it to a
high-dimensional belief representation and
age-specific interventions.

At each decision time $t_j$, the agent receives
a finite-dimensional belief summary comprising
posterior means and standard deviations of selected
epidemiological quantities and latent transmission
intensities by age group. This representation is
augmented with fully observable quantities:
the previous intervention, remaining decision
horizon and remaining social budget.
The resulting representation accounts for both
epidemic uncertainty and the remaining resources
and opportunities for intervention.

For a fixed Lagrangian multiplier $\lambda$,
the daily reward is
\begin{equation}
r_t^\lambda
=
-c\left[
\alpha\frac{d_t}{D^G}
+(1-\alpha)\frac{u_t}{U^G}
+\lambda\frac{L(a_t)}{B_c}
\right],
\label{eq:rl_daily_reward}
\end{equation}
where $c$ is a rescaling constant, $d_t$ denotes
new deaths and $u_t$ denotes total ICU occupancy
on day $t$. The government reference values
$D^G$ and $U^G$ normalise cumulative deaths
and ICU patient-days, respectively.

Interventions remain fixed within each decision
period, giving the decision-level reward
\begin{equation}
R_j^\lambda
=
\sum_{t=t_j}^{t_j+\Delta_j-1}r_t^\lambda,
\label{eq:rl_block_reward}
\end{equation}
where $\Delta_j$ is the intervention duration.
The cumulative return includes health consequences
after the final intervention decision, preventing
the agent from favouring less restrictive actions
whose consequences fall outside the decision horizon.

At each decision point, training rollouts are
generated over the remaining horizon, with initial
latent states sampled from the current particle
distribution. The epidemic model (Section~3)
generates stochastic state transitions and
synthetic surveillance observations, which are
assimilated by the particle filter to produce
belief-derived states and rewards for DDQN training.
The trained network identifies the $K$ interventions
with the highest predicted action values.
Each candidate is evaluated through $M$ Monte Carlo
rollouts, with subsequent decisions guided by
the learned DDQN policy. The intervention with
the highest average cumulative reward is selected.
These rollouts propagate both epidemic and observation
uncertainty from the current filtering distribution.

The selected intervention is implemented in the
counterfactual environment for the corresponding
decision period. Newly generated surveillance
observations, distinct from training observations,
are assimilated daily by the particle filter.
At the next decision point, DDQN is retrained using
simulations conditioned on the updated belief.
Algorithm~\ref{alg:receding_rl} summarises this
receding-horizon procedure.

\begin{algorithm}[t]
\caption{Receding-Horizon Belief-State Reinforcement Learning}
\label{alg:receding_rl}

\noindent\textbf{Input:} Initial belief $\widehat b_{t_1}$, action space $\mathcal A$, Lagrangian multiplier $\lambda$.\par

\noindent\textbf{Output:} Deployed interventions $a_1,\ldots,a_7$.\par

\noindent\textbf{for} $j=1,\ldots,7$ \textbf{do}
\begin{list}{}{\setlength{\leftmargin}{1.2em}\setlength{\rightmargin}{0pt}\setlength{\topsep}{2pt}\setlength{\parsep}{2pt}}
\item[]

Generate training rollouts from the current belief:
\[
\mathcal D_j
=
\mathrm{Simulate}(\widehat b_{t_j},\mathcal A).
\]

Train the DDQN action-value function:
\[
Q_{\theta_j}
=
\mathrm{DDQN}(\mathcal D_j,R^\lambda).
\]

Select the intervention by Monte Carlo evaluation:
\[
a_j
=
\arg\max_{a\in\mathcal A_j^{\mathrm{top}}}
\frac{1}{M}
\sum_{m=1}^{M}
G_j^{(m)}(a;Q_{\theta_j}).
\]

Apply $a_j$ for $\Delta_j$ days and update the belief
using the newly generated surveillance observations:
\[
\widehat b_{t_{j+1}}
=
\mathrm{PF}_{\Delta_j}
\left(
\widehat b_{t_j},
\mathbf Y^{(j)};a_j
\right).
\]
\end{list}
\noindent\textbf{end for}
\end{algorithm}

Here, $\mathcal D_j$ denotes the simulated training
data, $\theta_j$ the DDQN network parameters and
$\mathcal A_j^{\mathrm{top}}$ the $K$ interventions
with the highest predicted action values.
The quantity $G_j^{(m)}(a;Q_{\theta_j})$ denotes
the cumulative return in the $m$-th Monte Carlo
rollout over the remaining horizon, applying $a$
initially and following the learned DDQN policy
thereafter.
The operator $\mathrm{PF}_{\Delta_j}$ denotes the
particle filter (Section~3.3), which assimilates
the counterfactual observations $\mathbf Y^{(j)}$
generated after deploying $a_j$, yielding the
updated belief.

Further details on the belief representation,
DDQN formulation, training and Monte Carlo action
evaluation are provided in Section~D.2 of the
supplementary material.

\section{Experiments}
\label{sec:results}

\subsection{Predictive Validation in England}
\label{sec:eng_predictive_validation}

We assess the calibrated epidemic model through
sequential one-day-ahead predictions of confirmed
cases under historical government interventions
(Table~\ref{tab:england_government_actions}).
Following initial calibration, the particle filter
is updated daily using surveillance observations.
Given the filtering distribution $b_{t-1}$
(Equation~\ref{eq:epi_filter_target}), the
one-day-ahead predictive distribution is
\begin{equation}
p_{\widehat{\boldsymbol\vartheta}}
\left(
\mathbf Y_t
\mid
\mathbf Y_{1:t-1},a^G_{0:t-1}
\right),
\label{eq:eng_one_step_prediction}
\end{equation}
where $a^G_{0:t-1}$ denotes past government
interventions. This distribution is approximated
by propagating weighted particles from
$\widehat b_{t-1}$ through the stochastic epidemic
and observation models (Section~\ref{sec:model}).
Predictive means and 95\% predictive intervals
are computed before assimilating $\mathbf Y_t$,
which subsequently updates the belief.
Parameters are re-estimated using observations
through 6 December 2020, with updated estimates
applied from 7 December onwards, avoiding the
use of future surveillance information.

\begin{figure}[!htbp]
\centering
\paperfigure[
width=.94\linewidth,
height=.38\textheight,
keepaspectratio
]{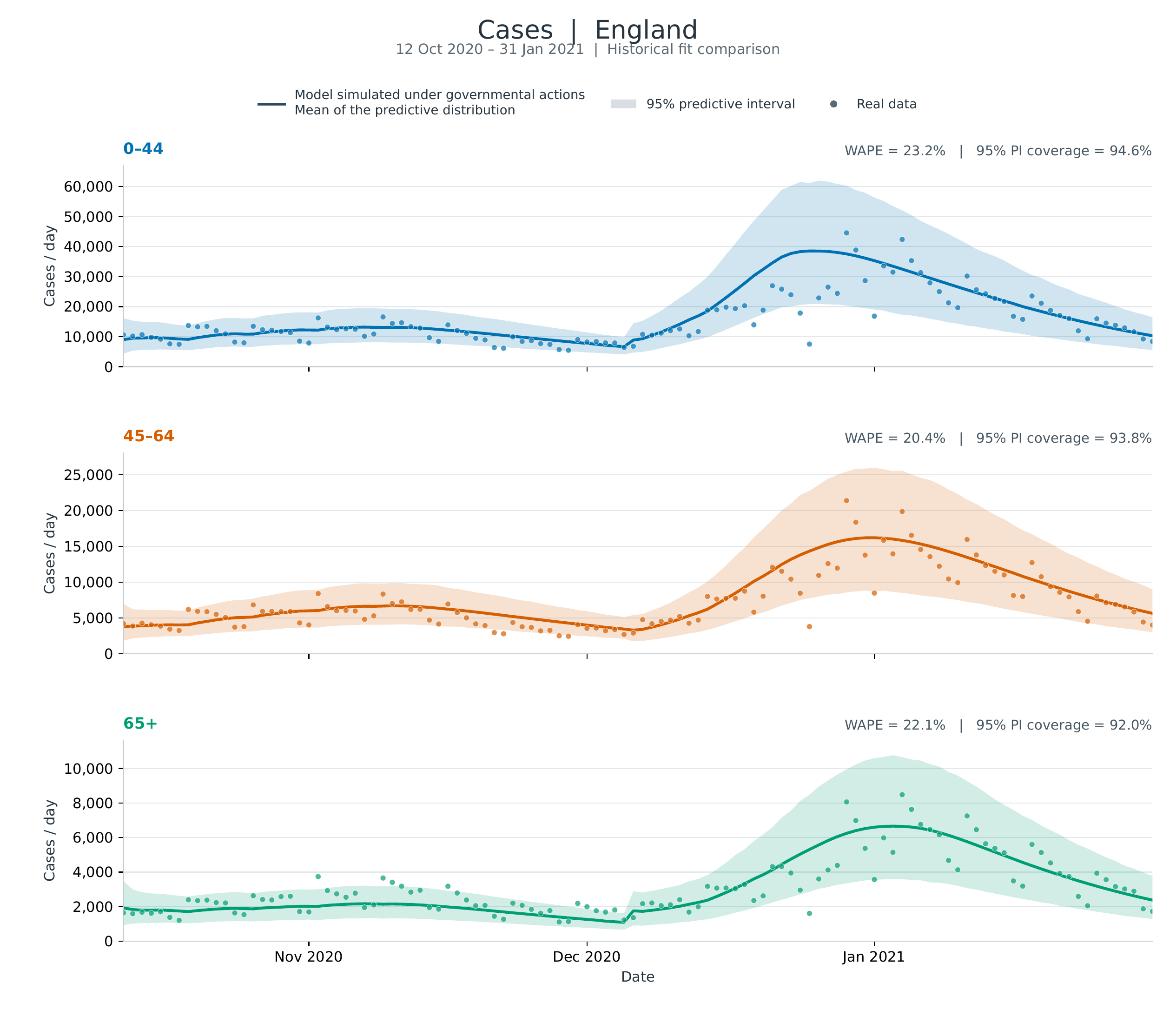}
\caption{England: one-day-ahead confirmed case predictions
under historical government interventions
(12 October 2020--31 January 2021).
Lines denote predictive means, shaded regions
95\% predictive intervals and points observed counts.}
\label{fig:eng_hist_fit}
\end{figure}

Figure~\ref{fig:eng_hist_fit} compares the resulting
predictions with observed cases across the three
age groups.

Predictive accuracy is assessed using the weighted
absolute percentage error (WAPE) for age group $r$:
\begin{equation}
\operatorname{WAPE}_r
=
\frac{
\sum_t
\left|
Y^C_{r,t}
-
\widehat m^C_{r,t|t-1}
\right|
}{
\sum_t Y^C_{r,t}
},
\label{eq:eng_wape}
\end{equation}
where $Y^C_{r,t}$ is the observed daily case count
and $\widehat m^C_{r,t|t-1}$ its one-day-ahead
predictive mean. The sums span the evaluation period,
with smaller WAPE values indicating greater accuracy.
The resulting values are 23.2\%, 20.4\% and 22.1\%
for ages 0--44, 45--64 and 65+, respectively,
indicating consistent predictive accuracy across
age groups.

Empirical coverage of the 95\% predictive intervals,
measured by the proportion of observations within
the predictive bounds, is 94.6\%, 93.8\% and 92.0\%,
respectively. Coverage is close to the nominal
level, although somewhat lower for the oldest group.

The predictions capture the November decline and
subsequent winter increase in cases, with wider
intervals during higher incidence. Together with
WAPE and coverage results, this supports the model's
ability to reproduce the main epidemic features under
historical interventions. Predictive uncertainty
remains conditional on the calibrated parameters.

\subsection{England: Budget-Constrained Intervention Policies}
\label{sec:eng_results}

\begin{figure}[H]
\centering
\paperfigure[width=.90\linewidth,height=.38\textheight,keepaspectratio]{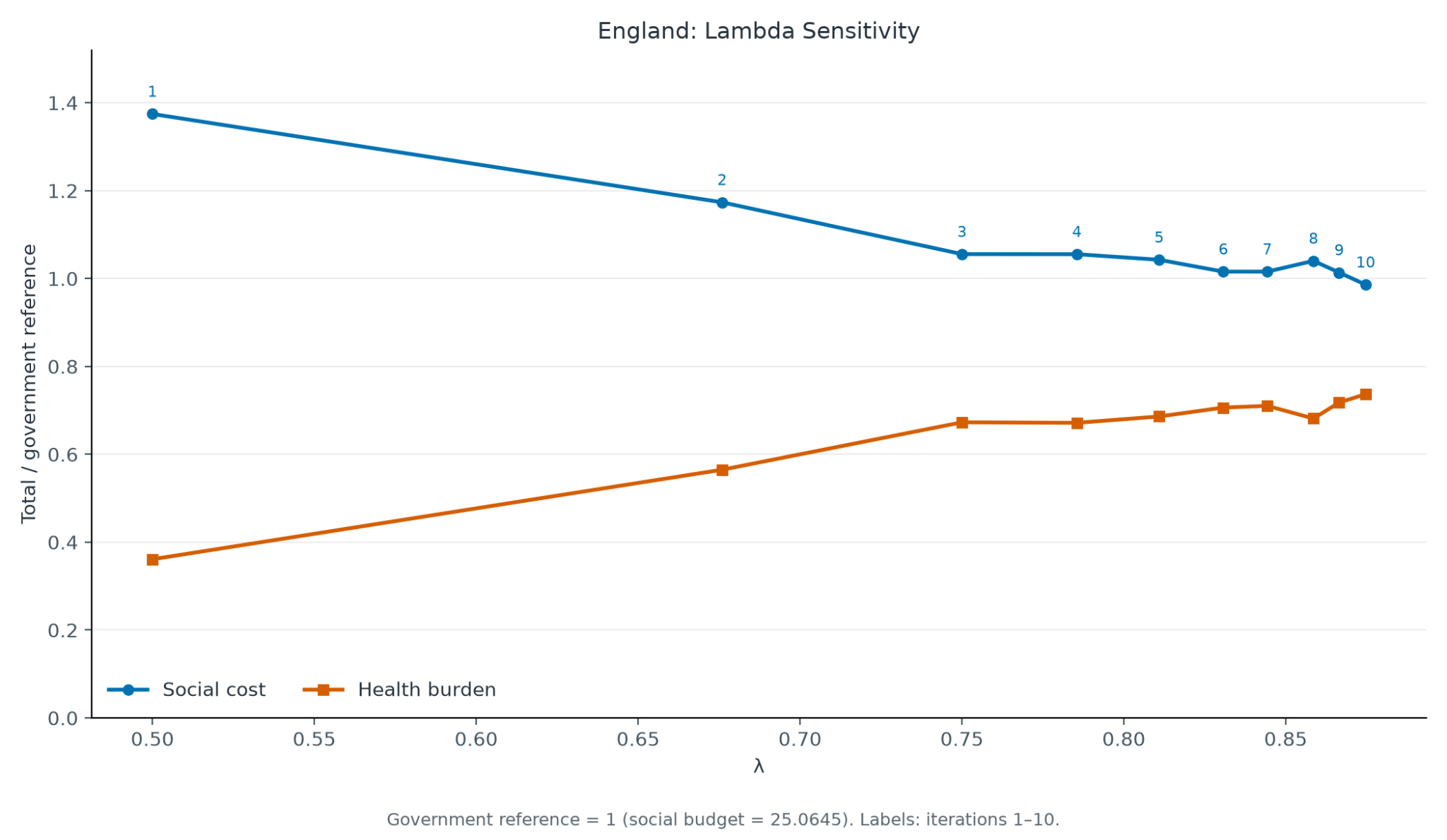}
\caption{England: realised social cost and health burden relative to the government reference across ten Lagrangian iterations, plotted against $\lambda$.}
\label{fig:eng_sensitivity}
\end{figure}

We examine the first and tenth Lagrangian iterations
($\lambda=0.500$ and $0.875$).
Figure~\ref{fig:eng_sensitivity} shows that increasing
the multiplier generally reduces social expenditure
at the expense of greater health burden.
First-iteration trajectories and dual-iteration
diagnostics are reported in Section~E.1 of the
supplementary material.

\begin{figure}[!htbp]
\centering
\paperfigure[
width=.94\linewidth,
height=.38\textheight,
keepaspectratio
]{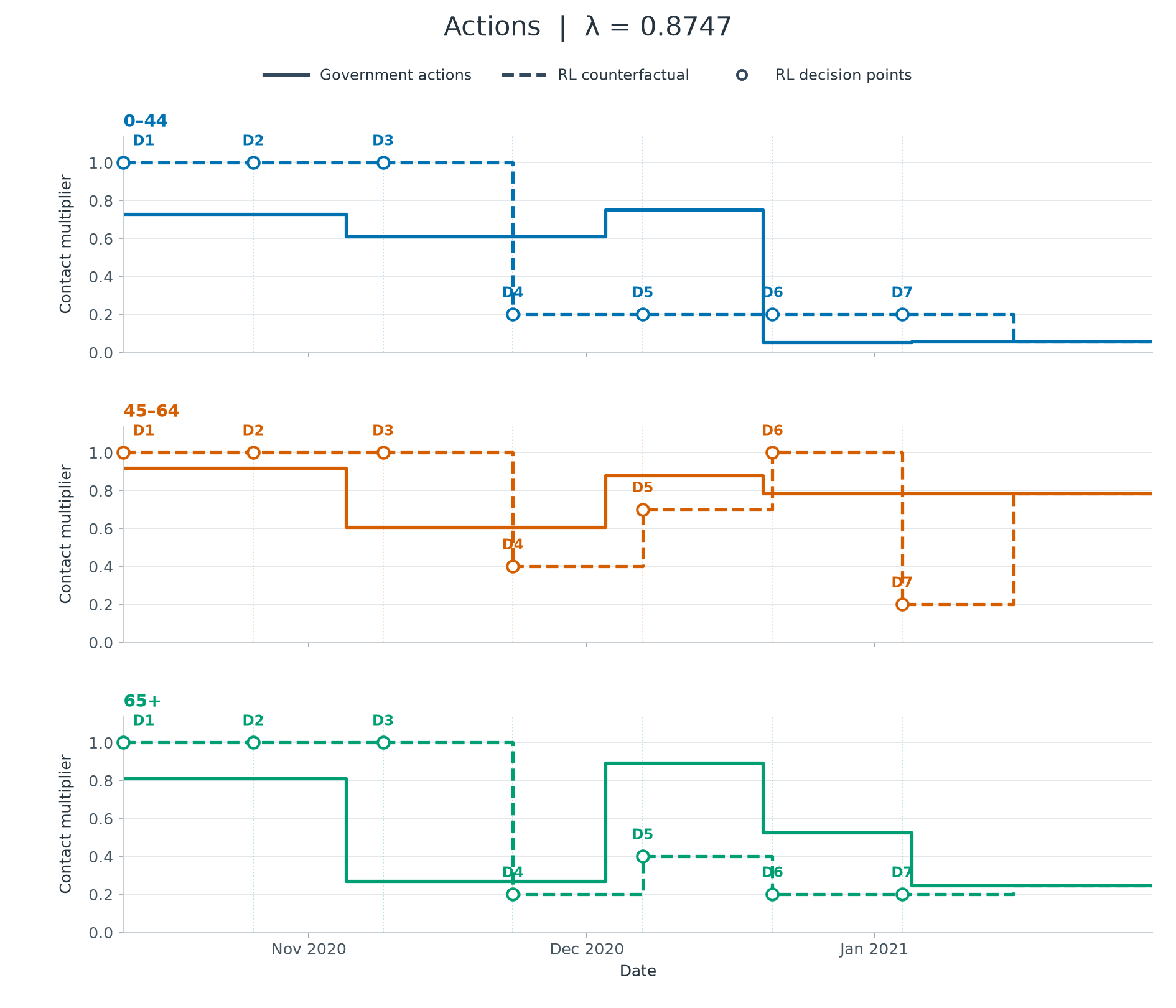}
\caption{England, tenth RL iteration
($\lambda=0.875$): age-specific contact
multipliers under the historical government
interventions and the counterfactual
RL policy.}
\label{fig:eng_iter10_actions}
\end{figure}

The tenth-iteration policy differs substantially
from the initial policy. Compared with the government,
it initially allows higher contact levels before
imposing stronger restrictions at subsequent
decision points (Figure~\ref{fig:eng_iter10_actions}).

\begin{figure}[!htbp]
\centering
\paperfigure[
width=.94\linewidth,
height=.38\textheight,
keepaspectratio
]{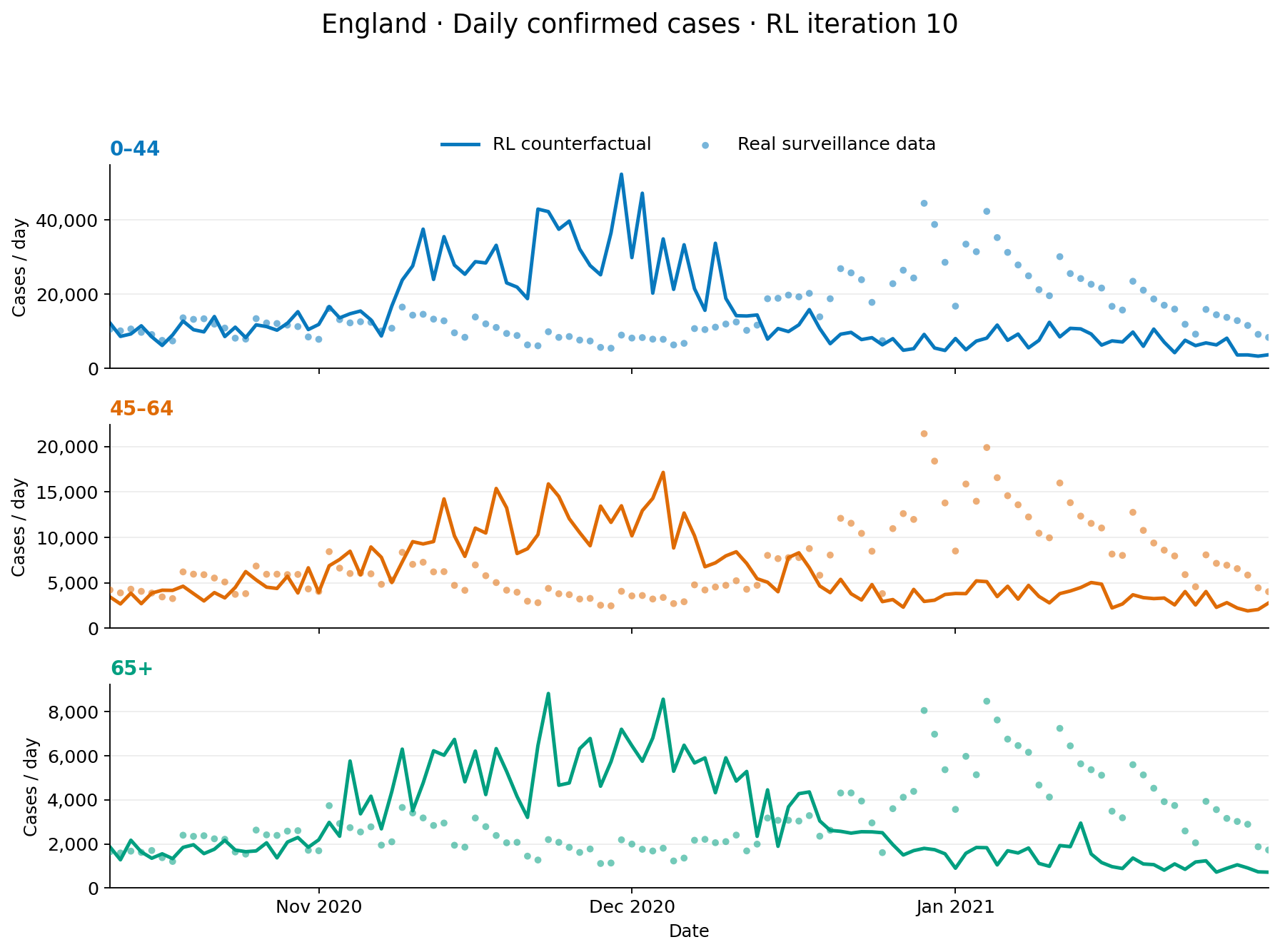}
\caption{England, tenth RL iteration:
simulated daily confirmed cases under
the counterfactual RL policy (solid lines)
and historically observed surveillance
counts (points), by age group.}
\label{fig:eng_iter10_cases}
\end{figure}

Figure~\ref{fig:eng_iter10_cases} shows an initial
increase in infections during November under RL,
largely avoided by the government lockdown.
Stronger RL restrictions throughout late November
and December subsequently reduce the winter wave,
whereas the government partially relaxed restrictions
ahead of Christmas.
This highlights a limitation of our social-cost
measure: equivalent contact reductions at different
times may have different economic consequences,
particularly for retail, hospitality and tourism
during December.

\begin{figure}[!htbp]
\centering
\paperfigure[
width=.94\linewidth,
height=.38\textheight,
keepaspectratio
]{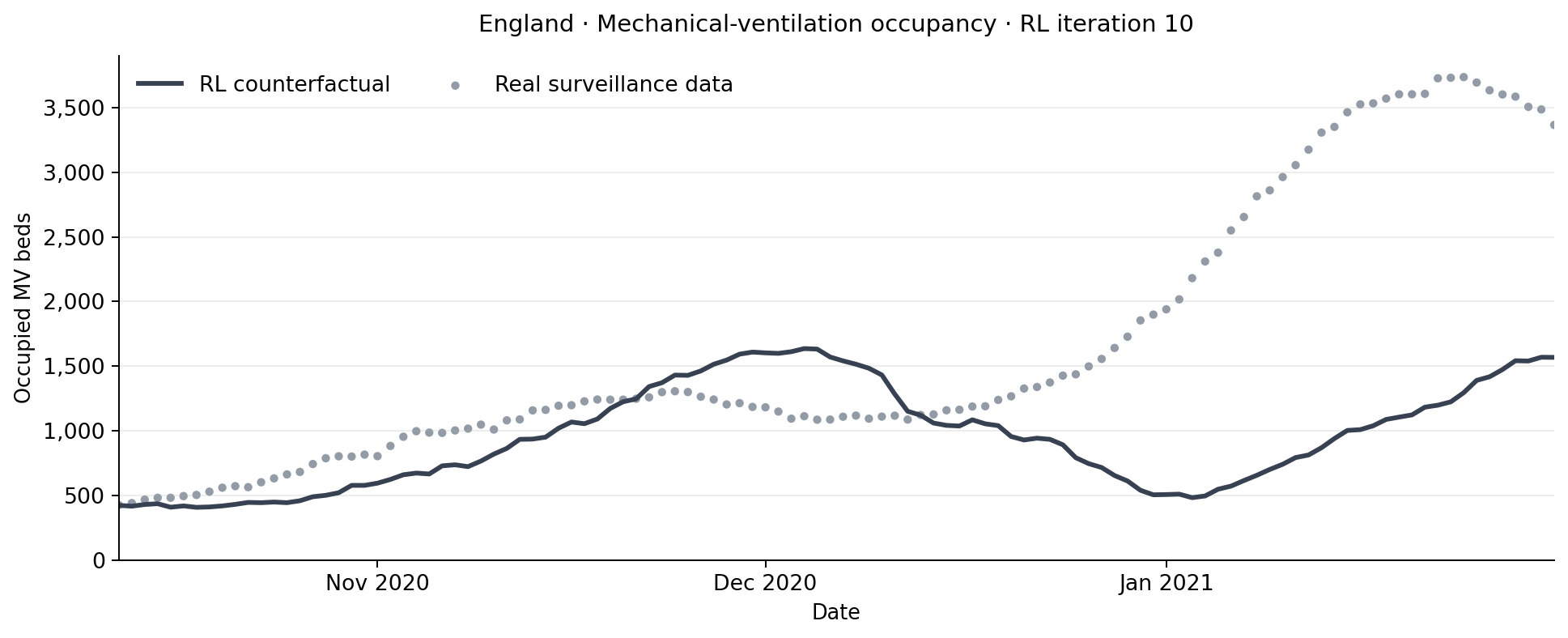}
\caption{England, tenth RL iteration:
counterfactual mechanical-ventilation
occupancy (solid line) and historically
observed occupancy (points).}
\label{fig:eng_iter10_mv}
\end{figure}

Counterfactual ICU mechanical-ventilation occupancy
initially exceeds historical observations before
declining, while historical occupancy reaches
considerably higher levels during the winter wave
(Figure~\ref{fig:eng_iter10_mv}).

Table~\ref{tab:eng_policy_comparison} compares
the government response with both RL policies.
Health burden and social expenditure follow
Equations~\ref{eq:rl_health_loss}
and~\ref{eq:rl_cumulative_social_cost},
respectively, with reward reported relative
to $c$ in Equation~\ref{eq:rl_daily_reward}.
Government mortality is historically observed,
while the ICU reference and RL clinical
outcomes are model-based.

\begin{table}[!htbp]
\centering
\small
\caption{England: comparison of the historical
government response with the RL policies
obtained at the first and tenth
Lagrangian iterations.}
\label{tab:eng_policy_comparison}
\begin{tabular}{lccc}
\toprule
Quantity
& Government
& RL, iter. 1
& RL, iter. 10\\
\midrule
Deaths (individuals)
& 72,856 & 33,864 & 53,968\\
ICU burden (patient-days)
& 468,700 & 150,432 & 324,538\\
Health burden $\mathcal H$
& 1.000 & 0.393 & 0.717\\
Social cost $\mathcal S$ (contact-loss days)
& 25.0645 & 34.4520 & 24.7139\\
Reward $\mathcal R^\lambda/c$, $\lambda=0.500$
& $-1.500$ & $-1.080$ & ---\\
Reward $\mathcal R^\lambda/c$, $\lambda=0.875$
& $-1.875$ & --- & $-1.579$\\
\bottomrule
\end{tabular}
\end{table}

The first-iteration RL policy reduces mortality by 53.5\%
relative to historical observations and simulated ICU burden
by 67.9\% relative to the government reference. Health burden
falls to 0.393, but social expenditure exceeds the government
budget by approximately 37.5\%.

At the tenth iteration, mortality and ICU burden
are reduced by 25.9\% and 30.8\%, respectively,
with a health burden of 0.717.
Social expenditure falls to 24.7139 contact-loss
days, below the government budget of 25.0645,
while cumulative reward exceeds that of the
government at the corresponding multiplier.

These results illustrate how RL-based optimal
control can reduce modelled health burden by
adjusting intervention timing and intensity
while respecting the cumulative social-cost budget.
Daily mortality comparisons are presented in
Section~E.2 of the supplementary material.
\subsection{Belgium: Counterfactual Intervention Results}
\label{sec:bel_results}

\begin{figure}[!htbp]
\centering
\paperfigure[
width=.94\linewidth,
height=.38\textheight,
keepaspectratio
]{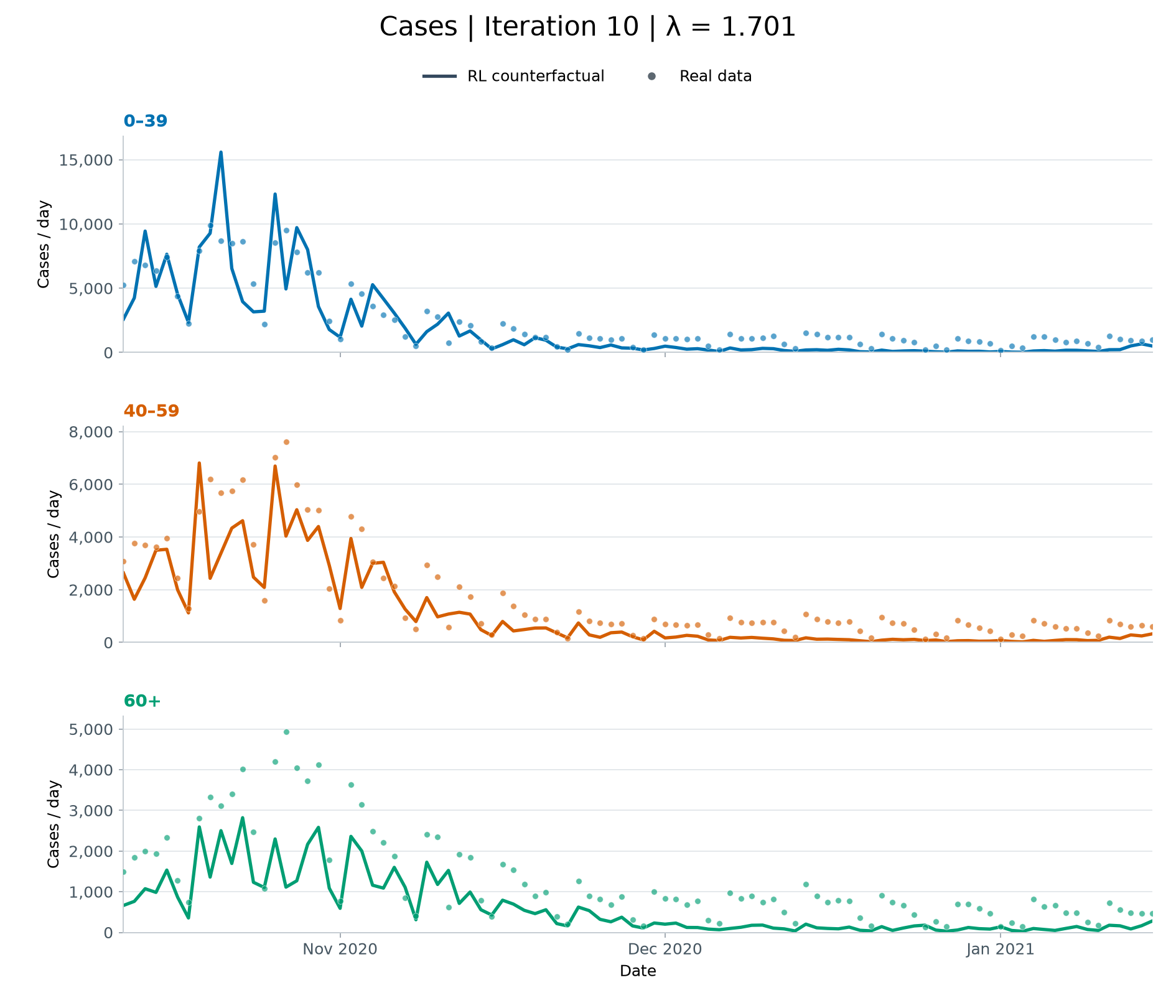}
\caption{Belgium, tenth RL iteration
($\lambda=1.701$): simulated daily confirmed
cases under the counterfactual RL policy
(solid lines) and historically observed
cases (points). Surveillance age groups
are 0--39, 40--59 and 60+ years.}
\label{fig:bel_iter10_cases}
\end{figure}

We examine the tenth Lagrangian iteration
($\lambda=1.701$).
Figure~\ref{fig:bel_iter10_cases} shows an initial
increase in simulated cases under RL, followed by
a pronounced decline, with incidence subsequently
remaining below historical observations across
all three age groups.

Table~\ref{tab:bel_results} compares government
and RL outcomes using the health burden, social
cost and reward defined in
Equations~\ref{eq:rl_health_loss},
\ref{eq:rl_cumulative_social_cost}
and~\ref{eq:rl_daily_reward},
with reward reported relative to $c$.

\begin{table}[!htbp]
\centering
\small
\caption{Belgium: comparison of the historical
government response and the tenth-iteration
RL policy ($\lambda=1.701$).}
\label{tab:bel_results}
\begin{tabular}{lrr}
\toprule
Quantity & Government & RL\\
\midrule
Cumulative deaths (individuals)
& 12,324 & 10,869\\
ICU burden (patient-days)
& 95,037 & 61,506\\
Health burden $\mathcal H$
& 1.000 & 0.765\\
Social cost $\mathcal S$ (contact-loss days)
& 61.714 & 61.521\\
Cumulative reward $\mathcal R^\lambda/c$
& $-2.701$ & $-2.460$\\
\bottomrule
\end{tabular}
\end{table}

The RL policy reduces mortality by 11.8\% relative to
historical observations and simulated ICU burden by 35.3\%
relative to the government model reference. Health burden
falls to 0.765 and cumulative reward improves, while
realised social expenditure is 61.521 contact-loss days,
0.31\% below the government budget of 61.714.
As in England, improved health outcomes are
obtained within the government social-cost budget.
Age-specific interventions and comparisons of
mortality and ICU occupancy with historical
observations are presented in Section~E.3 of
the supplementary material.

\subsection{California: Counterfactual Intervention Results}
\label{sec:ca_results}

\begin{figure}[!htbp]
\centering
\paperfigure[
width=.94\linewidth,
height=.38\textheight,
keepaspectratio
]{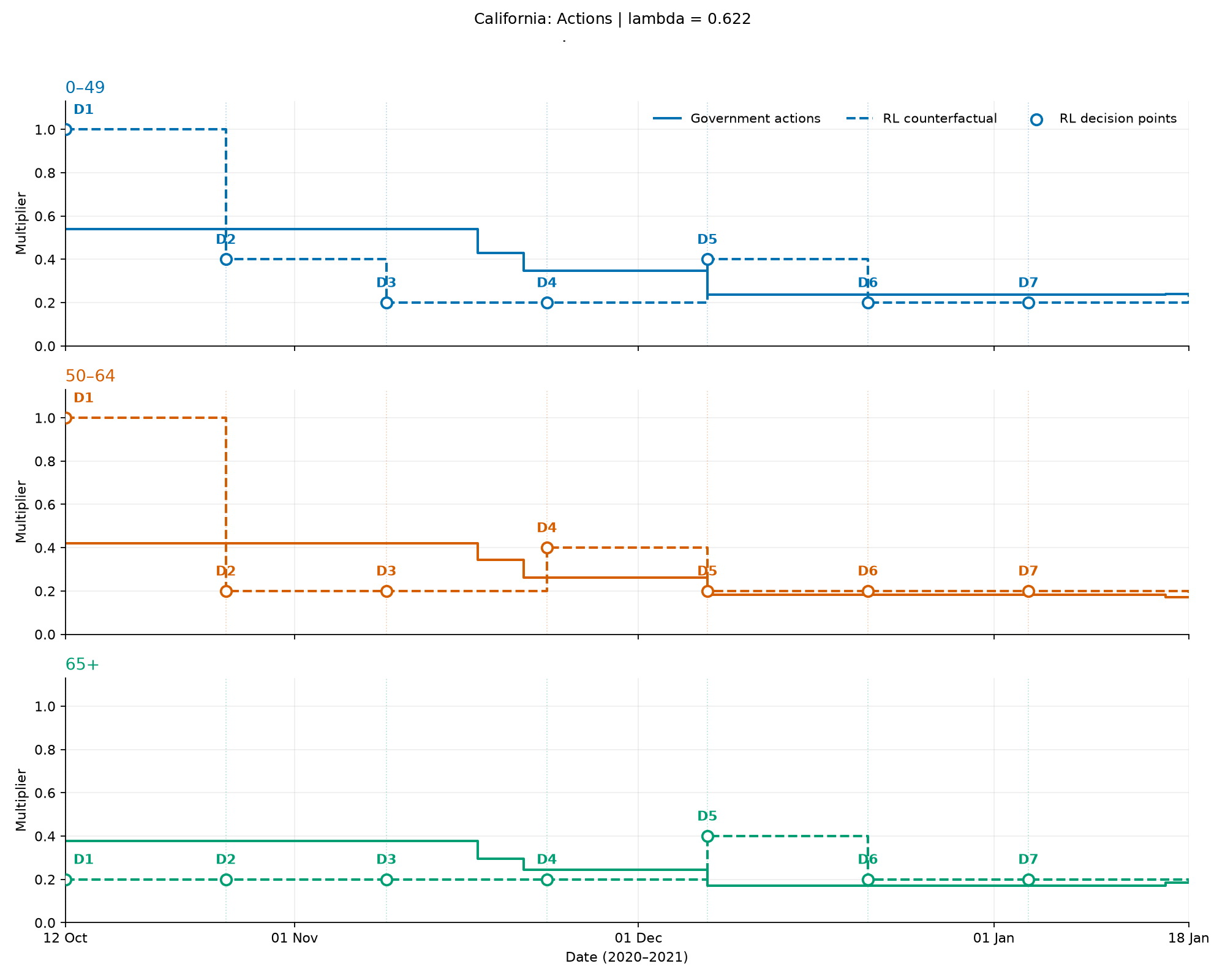}
\caption{California, twenty-fifth RL iteration
($\lambda=0.622$): comparison of government
and RL contact multipliers for the three age
groups (0--49, 50--64 and 65+ years).}
\label{fig:ca_iter25_actions}
\end{figure}

We examine the twenty-fifth Lagrangian iteration
($\lambda=0.622$), at which social expenditure
falls below the government budget.
Figure~\ref{fig:ca_iter25_actions} compares the
government and RL age-specific intervention
multipliers.

Table~\ref{tab:ca_results} compares government
and RL outcomes using the same definitions
as in England and Belgium.

\begin{table}[!htbp]
\centering
\small
\caption{California: comparison of the government
reference and the twenty-fifth-iteration
RL policy ($\lambda=0.622$).}
\label{tab:ca_results}
\begin{tabular}{lrr}
\toprule
Quantity & Government & RL\\
\midrule
Cumulative deaths (individuals)
& 42,103 & 37,862\\
ICU burden (patient-days)
& 377,985 & 344,275\\
Health burden $\mathcal H$
& 1.000 & 0.905\\
Social cost $\mathcal S$ (contact-loss days)
& 44.347 & 44.285\\
Cumulative reward $\mathcal R^\lambda/c$
& $-1.622$ & $-1.526$\\
\bottomrule
\end{tabular}
\end{table}

The RL policy reduces mortality and intensive-care
burden by 10.1\% and 8.9\%, respectively, relative
to the government reference. Health burden falls
to 0.905 and cumulative reward improves, while
social expenditure is 44.285 contact-loss days,
0.14\% below the government budget of 44.347.
These results are consistent with the improvements
obtained in England and Belgium.
The evolution of the Lagrangian multiplier and
clinical trajectories are presented in Section~E.4
of the supplementary material.

\section{Discussion and Conclusions}
\label{sec:discussion}

We extended the age-structured stochastic epidemic
model of \citet{Bouranis2026} to incorporate NPIs
through age-specific contact reductions, combining
sequential particle filtering and reinforcement
learning for decision-making under epidemic uncertainty.
Using reconstructed government interventions in
England, Belgium and California, we formulated
epidemic control as a constrained POMDP to assess
whether alternative intervention strategies could
improve health outcomes at comparable social costs.

The selected RL policies reduced mortality by 25.9\% in
England, 11.8\% in Belgium and 10.1\% in California, with
corresponding reductions in intensive-care burden of 30.8\%,
35.3\% and 8.9\%, respectively, relative to the government
reference outcomes. These improvements were obtained with
realised social costs below the reconstructed government
budgets, suggesting that changes in intervention timing and
age-specific intensity could improve the balance between
health outcomes and social restrictions.

Several limitations should be considered.
First, reconstructed government contact patterns
may reflect compliance, voluntary behavioural
changes and differences between announced restrictions
and realised social activity. Counterfactual
interventions, however, are applied directly to
contact matrices, implicitly assuming that the
corresponding behavioural changes would occur.
Explicitly modelling compliance and its dependence
on intervention intensity and duration would
improve the realism of future evaluations.

Second, population-weighted contact reductions
do not capture the wider economic consequences
of restrictions, which may depend on their timing.
This is particularly relevant in England, where
the RL policy favoured stronger restrictions during
late November and December, whereas the government
partially relaxed restrictions ahead of Christmas.
Despite improved simulated health outcomes,
the RL schedule could have imposed additional
costs on retail, hospitality and other economic
activities. Our framework could accommodate
these effects by introducing a time-dependent
economic loss $E_t(a_t)$ into the reward,
with an additional weighting coefficient,
or by imposing a separate economic-cost constraint.

For prospective decision support, policy makers
need not reproduce historical interventions or
execute the outer multiplier loop at every decision.
They could instead prescribe an acceptable cumulative
social cost and select a multiplier through simulations
before deployment. Alternatively, an ICU capacity
target could motivate a constraint on peak occupancy,
potentially formulated as a chance constraint.
The multiplier could remain fixed while the
receding-horizon controller updates recommendations
using incoming surveillance information.
Recalibration may be necessary if objectives or
epidemic conditions change, since a fixed multiplier
alone does not guarantee budget or capacity targets.

Methodological extensions could include continuous
action spaces, allowing more precise age-specific
interventions through algorithms such as soft
actor-critic \citep{Haarnoja2018}.
Recent model-based RL approaches, including TD-MPC2
\citep{Hansen2024} and Dreamer \citep{Hafner2025},
also merit investigation, particularly regarding
their effectiveness under partial observation
and explicit constraints.

Finally, while particle filtering accounts for
latent-state uncertainty, uncertainty in calibrated
parameters and reconstructed contact matrices
was not fully propagated through policy evaluation.
Future work could explore alternative epidemic
models, more comprehensive uncertainty quantification
and additional contact information.
Mobility-informed contact reconstructions, such as
those investigated by \citet{DiDomenico2026},
could support further assessment of policy robustness.

Although retrospective simulations do not establish
how the selected policies would perform in practice,
our findings highlight the potential of combining
statistical inference and reinforcement learning
to support, rather than replace, public-health
decision-making. Addressing behavioural responses,
economic costs and model uncertainty represents
an important direction towards developing practical
decision-support tools for future pandemics.

% DECLARATIONS

\section*{Data availability}

The data sources are publicly available and described
in Section~\ref{sec:data}.

Processed datasets and Python code reproducing the
England and Belgium analyses are available at
\url{https://github.com/giacomoiannucci01/epidemic-counterfactual-rl}.

\section*{Declaration of generative AI use}

OpenAI Codex was used for programming
assistance, debugging and computational implementation.
OpenAI ChatGPT assisted with language editing
and LaTeX preparation. All AI-assisted material
was reviewed and verified by the authors, who
retain full responsibility for the originality,
accuracy and integrity of the research and manuscript,
including its references.

\section*{Funding}

This research was supported by a UCL doctoral
studentship awarded to G.I.

\section*{Disclosure statement}

The authors declare no competing interests.

\section*{Author contributions}

G.I. collected and processed the data, developed
the computational implementation, conducted the
experiments, analysed the results and drafted the
manuscript. P.B., A.B. and N.D. contributed to
conceptual and methodological development,
experimental design and interpretation.
All authors contributed to scientific discussions,
critical evaluation of the results, and preparation
of the final manuscript.

% Supplementary material (original sections A--E).
\clearpage
\begin{center}
  {\LARGE\bfseries Supplementary Material\par}
  \vspace{0.35em}
  {\large Reinforcement Learning for Multitype Epidemic Control\par}
\end{center}

\appendix
\setcounter{equation}{0}
\setcounter{figure}{0}
\setcounter{table}{0}
\renewcommand{\theequation}{S\arabic{equation}}
\renewcommand{\thefigure}{S\arabic{figure}}
\renewcommand{\thetable}{S\arabic{table}}
\renewcommand{\theHequation}{supp.\arabic{equation}}
\renewcommand{\theHfigure}{supp.\arabic{figure}}
\renewcommand{\theHtable}{supp.\arabic{table}}

\section{Stochastic Epidemic Dynamics}
\label{app:dynamics}
\subsection{Construction of Contact Matrices}
\label{app:contact_matrices}

For England, the reference contact matrix $C^0$
is constructed from the CoMix contact matrices
of \citet{MundayCoMix2021}, using the fourth
survey period, covering 4 September--12 October
2020. The original $9\times9$ matrix is aggregated
to the three model age groups using population
weights. The household proportions are obtained
from the household and all-setting contact matrices
of \citet{Prem2021}, aggregated to the same age
groups and symmetrised across age pairs.
These proportions are applied elementwise to
the CoMix reference matrix to obtain $C^H$,
with $C^{NH}=C^0-C^H$.

For Belgium, $C^0$ is constructed from the
pre-pandemic POLYMOD survey of \citet{Mossong2008},
using the same population-weighted aggregation.
The household component is constructed using
setting-specific information from POLYMOD and
the Belgian CoMix surveys
\citep{Coletti2020,Verelst2021}.
For each age pair, we take the minimum
population-weighted at-home contact volume
across the available survey periods.
This avoids assigning a fixed household
component that exceeds the total contact
rates observed during government restrictions.

For California, we use the synthetic state-specific
contact matrices of \citet{Mistry2021}, aggregated
using the 2020 California population.
The original matrices comprise 85 age categories,
with the final category covering ages 84 and above.
The non-household component combines school,
workplace and community contacts. The resulting household and non-household contact
matrices for California are
\[
C^H=
\begin{pmatrix}
3.3303 & 0.4678 & 0.1799\\
1.6741 & 1.4063 & 0.4856\\
0.7822 & 0.5899 & 1.5824
\end{pmatrix},
\qquad
C^{NH}=
\begin{pmatrix}
8.4084 & 1.4895 & 0.5059\\
5.3308 & 1.6956 & 0.4984\\
2.1996 & 0.6055 & 0.3409
\end{pmatrix}.
\]
Household contacts account for approximately
29.94\% of total population-weighted reference
contacts.

Demographic reciprocity is imposed after age
aggregation in England and Belgium, and before
aggregation in California. In Belgium, the
household component is also adjusted to satisfy
reciprocity. Consequently, both contact components
satisfy
\[
N_gC^H_{gh}=N_hC^H_{hg},
\qquad
N_gC^{NH}_{gh}=N_hC^{NH}_{hg}.
\]
The intervention-dependent contact matrix
in Equation~2 therefore preserves demographic
reciprocity:
\begin{equation}
\begin{aligned}
N_gC_{gh}(a)
&=N_gC^H_{gh}
+\sqrt{a_ga_h}\,N_gC^{NH}_{gh}\\
&=N_hC^H_{hg}
+\sqrt{a_ga_h}\,N_hC^{NH}_{hg}\\
&=N_hC_{hg}(a).
\end{aligned}
\label{eq:app_reciprocity}
\end{equation}

As an illustration, the English age group 0--44
has approximately 2.264 household and 4.288
non-household daily contacts per individual.
Under the intervention $a_1=0.4$, the contact
rate decreases from 6.552 to
\[
C_{11}(a)=2.264+0.4(4.288)\approx3.979.
\]
Thus, a 60\% reduction in non-household contacts
corresponds to approximately a 39.2\% reduction
in total contacts.

\subsection{Stochastic Transmission Intensities}
\label{app:transmission}

We adopt the same stochastic transmission process
in England, Belgium and California. For each age group $g$, we write
\begin{equation}
q_{g,t}
=
\exp(\ell_t+b_{g,t}),
\qquad
\sum_{g=1}^{3}b_{g,t}=0,
\label{eq:app_q_decomposition}
\end{equation}
where $\ell_t$ denotes the common
log-transmission component and $b_{g,t}$
the age-specific deviation from this
common level.

The common component evolves as
\begin{equation}
\ell_{t+1}
=
\ell_t+\sigma_\ell\varepsilon_{t+1},
\qquad
\varepsilon_{t+1}\sim\mathcal N(0,1),
\label{eq:app_q_common}
\end{equation}
while the age-specific deviations satisfy
\begin{equation}
b_{g,t+1}
=
b_{g,t}
+
\sigma_b
\left(
\eta_{g,t+1}
-\frac{1}{3}
\sum_{h=1}^{3}\eta_{h,t+1}
\right),
\label{eq:app_q_age}
\end{equation}
where the innovations $\eta_{g,t+1}$
are independent standard normal variables,
independent also of $\varepsilon_{t+1}$.

The centring of the age-specific innovations
preserves the constraint
$\sum_g b_{g,t}=0$.
Consequently, the common component
determines the geometric mean of the
three transmission intensities:
\begin{equation}
\exp(\ell_t)
=
\left(
\prod_{g=1}^{3}q_{g,t}
\right)^{1/3}.
\label{eq:app_q_geometric}
\end{equation}
The deviations $b_{g,t}$ therefore
represent differences in transmission
intensity between population groups,
while $\ell_t$ captures fluctuations
shared across all three groups.

Writing
$\boldsymbol r_t=
(\log q_{1,t},\log q_{2,t},
\log q_{3,t})^\top$,
the covariance matrix of the daily
innovations in
Equation~5
is
\begin{equation}
\Sigma_q
=
\sigma_\ell^2
\boldsymbol{1}\boldsymbol{1}^{\top}
+
\sigma_b^2
\left(
I_3-\frac{1}{3}
\boldsymbol{1}\boldsymbol{1}^{\top}
\right).
\label{eq:app_q_covariance}
\end{equation}

The first term introduces common
stochastic fluctuations in transmission,
while the second permits additional
variation between age groups.
The process has zero drift on the
logarithmic scale, with positive
correlations between the innovations
of different age groups.

For all three settings, we use
daily innovation standard deviations
$\sigma_\ell=0.10$ and $\sigma_b=0.08$.
These process-noise parameters are
fixed modelling choices rather than
parameters estimated through the
approximate likelihood procedure
in Section~3.2.

The initial transmission levels are
calibrated separately for the three
settings, as detailed in
Appendix~\ref{app:calibration}.
The latent transmission intensities
are subsequently propagated jointly
with the epidemic compartments, and
their conditional distribution is
updated through particle filtering
as surveillance observations
become available.

\subsection{Compartmental Transitions}

Let $p_E$ and $p_I$ denote the daily
transition probabilities between successive
exposed and infectious stages.
The progression flows are
\begin{align}
F^{E_1E_2}_{g,t}
&\sim
\operatorname{Bin}(E_{1,g,t},p_E),
\\
F^{E_2I_1}_{g,t}
&\sim
\operatorname{Bin}(E_{2,g,t},p_E),
\\
F^{I_1I_2}_{g,t}
&\sim
\operatorname{Bin}(I_{1,g,t},p_I).
\label{eq:app_progression}
\end{align}

The second infectious stage has a
total exit count
\begin{equation}
J^I_{g,t}
\sim
\operatorname{Bin}(I_{2,g,t},p_I).
\end{equation}

Conditional on this exit count,
the number entering hospital is
\begin{align}
F^{I_2H}_{g,t}\mid J^I_{g,t}
&\sim
\operatorname{Bin}(J^I_{g,t},\pi_{H,g,t}),
\\
F^{I_2R}_{g,t}
&=
J^I_{g,t}-F^{I_2H}_{g,t},
\label{eq:app_ih}
\end{align}
where $\pi_{H,g,t}$ is the probability
of hospitalisation conditional on leaving
the second infectious stage.

Similarly, hospital exits follow
\begin{equation}
J^H_{g,t}
\sim
\operatorname{Bin}(H_{g,t},\delta_{H,g,t}),
\end{equation}
and are allocated according to
\begin{align}
F^{HU}_{g,t}\mid J^H_{g,t}
&\sim
\operatorname{Bin}(J^H_{g,t},\pi_{U,g,t}),
\\
F^{HR}_{g,t}
&=
J^H_{g,t}-F^{HU}_{g,t}.
\end{align}

Finally, intensive-care departures satisfy
\begin{equation}
F^{UR}_{g,t}
\sim
\operatorname{Bin}(U_{g,t},\delta_{U,t}).
\label{eq:app_ur}
\end{equation}

These conditional allocations ensure
that individuals leaving a given
compartment are assigned to mutually
exclusive clinical outcomes.

The resulting compartmental recursions are
\begin{align}
S_{g,t+1}
&=S_{g,t}-F^{SE}_{g,t},
\\
E_{1,g,t+1}
&=E_{1,g,t}+F^{SE}_{g,t}
-F^{E_1E_2}_{g,t},
\\
E_{2,g,t+1}
&=E_{2,g,t}+F^{E_1E_2}_{g,t}
-F^{E_2I_1}_{g,t},
\\
I_{1,g,t+1}
&=I_{1,g,t}+F^{E_2I_1}_{g,t}
-F^{I_1I_2}_{g,t},
\\
I_{2,g,t+1}
&=I_{2,g,t}+F^{I_1I_2}_{g,t}
-F^{I_2H}_{g,t}-F^{I_2R}_{g,t},
\\
H_{g,t+1}
&=H_{g,t}+F^{I_2H}_{g,t}
-F^{HU}_{g,t}-F^{HR}_{g,t},
\\
U_{g,t+1}
&=U_{g,t}+F^{HU}_{g,t}
-F^{UR}_{g,t},
\\
R_{g,t+1}
&=R_{g,t}+F^{I_2R}_{g,t}
+F^{HR}_{g,t}+F^{UR}_{g,t}.
\label{eq:app_compartments}
\end{align}

Consequently,
\begin{equation}
\sum_{k\in\{S,E_1,E_2,I_1,I_2,H,U,R\}}
X_{k,g,t}=N_g,
\label{eq:app_conservation}
\end{equation}
for every age group and simulation day.

Following the modelling assumptions adopted
in the Bernadette epidemic-modelling framework
\citep{Bouranis2026,BouranisBernadette2025},
we fix the mean durations of the exposed
and infectious periods at three and four
days, respectively. Since each period
comprises two successive stages with
geometrically distributed residence times,
its expected total duration is $2/p$,
where $p$ denotes the daily progression
probability. We therefore set
$p_E=2/3$ and $p_I=1/2$.

\subsection{Clinical Outcomes and Mortality}

We model mortality by distinguishing between
survival and death among individuals leaving
the infectious and clinical compartments.
Specifically, individuals leaving the second
infectious stage without hospitalisation,
leaving the hospital ward without entering
intensive care, or leaving intensive care
are assigned a fatal outcome with an
age- and pathway-specific probability.
Individuals progressing to hospital or
intensive care remain in the corresponding
compartment, and their subsequent outcomes
are determined when they leave it.

Let $\omega^{I_2}_g$, $\omega^H_g$ and
$\omega^U_g$ denote the probabilities of
death conditional on the respective exit
routes for age group $g$. Given the
numbers of individuals following each
route, deaths are generated independently
through binomial distributions:
\begin{align}
M^{I_2}_{g,t}\mid F^{I_2R}_{g,t}
&\sim
\operatorname{Bin}
(F^{I_2R}_{g,t},\omega^{I_2}_g),
\\
M^H_{g,t}\mid F^{HR}_{g,t}
&\sim
\operatorname{Bin}
(F^{HR}_{g,t},\omega^H_g),
\\
M^U_{g,t}\mid F^{UR}_{g,t}
&\sim
\operatorname{Bin}
(F^{UR}_{g,t},\omega^U_g).
\end{align}
Here, the three $M$ variables represent
the numbers of deaths occurring during
day $t$ through the respective clinical
pathways. The total number of deaths
recorded in age group $g$ is updated as
\begin{equation}
D_{g,t+1}
=
D_{g,t}+M^{I_2}_{g,t}
+M^H_{g,t}+M^U_{g,t}.
\label{eq:app_deaths}
\end{equation}

We follow the conventional interpretation
of the removed compartment in epidemic
models, whereby individuals who have
recovered or died are no longer involved
in disease transmission
\citep{Lazzizzera2021}.
Accordingly, all individuals completing
the above clinical pathways enter $R$,
regardless of whether they survive.
The variable $D_{g,t}$ separately records
the number of deaths up to day $t$,
allowing mortality to be evaluated without
introducing an additional population
compartment. Since deceased individuals
are already included in $R$, this
accounting preserves the population
conservation equation while retaining
the mortality information required for
the evaluation of intervention policies.

For England, the age-specific clinical
progression and mortality parameters are
informed by the epidemiological estimates
of \citet{Knock2021}. We adopt the same
conditional mortality probabilities for
Belgium as a parsimonious modelling
assumption, motivated by the broadly
comparable healthcare settings and
epidemiological characteristics of the
two Western European countries.
For California, we similarly use the English conditional
mortality probabilities as reference values, adapting
them using California surveillance data as described in Section~B.4.

\section{Observation Distributions and Parameter Calibration}
\label{app:observations}

\subsection{Observation Distributions}
\label{app:obs_distributions}

We specify the observation distributions underlying Section~3.2,
conditional on the augmented epidemic state $Z_t$.

\paragraph{Confirmed cases.}

The expected case counts are defined in Equation~7.
The surveillance and model age groups coincide in England and
California. In Belgium, confirmed cases are reported for ages
0--39, 40--59 and 60+, whereas the epidemic model uses ages
0--44, 45--64 and 65+ \citep{SciensanoOpenData2020}.
We therefore introduce a fixed age-mapping matrix $M$,
constructed from population overlaps using Belgian demographic
data \citep{EurostatPopulation2020}. For example, of 1,000
expected cases in the model group 0--44, approximately 882
are assigned to the surveillance group 0--39 and the
remaining 118 to the group 40--59. This assumes uniform
per-person incidence within each model age group and preserves
the total expected case count.

In all three applications, the infection-to-confirmation
delay is represented by a discretised Gamma distribution
\citep{Plank2025}. For England, the shape parameter is fixed
at 3 and the mean is estimated during the initial calibration.
For Belgium, we use a fixed shape of 2.1 and a mean of six
days to limit confounding between infection incidence,
case detection and reporting delays. The corresponding
delay estimates for California are reported in
Table~\ref{tab:app_archived_initial} and
Table~\ref{tab:ca_parameters}. The remaining tail probability is assigned to the final
lag, as described in Section~3.2.

Weekday reporting multipliers are estimated from the initial
surveillance observations, regularised towards one and
normalised to preserve the average weekly reporting level.
Accounting for these fluctuations helps distinguish reporting
effects from changes in infection incidence \citep{Gostic2020}.

We use the negative-binomial distribution in its
mean--dispersion parameterisation:
\begin{equation}
\begin{aligned}
f_{\mathrm{NB2}}(y;m,\phi)
&=
\frac{\Gamma(y+\phi)}
{\Gamma(\phi)\Gamma(y+1)}
\left(\frac{\phi}{\phi+m}\right)^\phi
\left(\frac{m}{\phi+m}\right)^y,\\
\operatorname{Var}(Y\mid m,\phi)
&=m+\frac{m^2}{\phi},
\end{aligned}
\label{eq:app_nb2}
\end{equation}
where $m>0$ is the conditional mean and $\phi>0$ is the
size parameter controlling overdispersion
\citep{Brauner2021,ZhaoWong2023}.

To account for occasional reporting anomalies, we use a robust
case observation likelihood in England and California. Using
$c$ to index the study population, this is given by
\begin{equation}
\begin{aligned}
p_c(\mathbf Y_t^{C,c}\mid Z_t)
={}&(1-\varepsilon_c)
\prod_{r=1}^{3}
f_{\mathrm{NB2}}
(Y_{r,t}^{C,c};m_{r,t}^{C,c},\phi_r^{C,c})\\
&+\varepsilon_c
\prod_{r=1}^{3}
f_{\mathrm{NB2}}
(Y_{r,t}^{C,c};m_{r,t}^{C,c},\zeta_c\phi_r^{C,c}).
\end{aligned}
\label{eq:app_cases_joint}
\end{equation}
Both applications use $\varepsilon_c=0.01$ and
$\zeta_c=0.05$, allowing greater variability on a small
proportion of reporting days without changing the conditional
mean. The mixture indicator is shared across age groups.
These are fixed robustness settings. Belgium uses the
standard negative-binomial specification ($\varepsilon_c=0$).

In England, temporal variation in case ascertainment is
represented by a common logit-scale random walk:
\begin{equation}
\begin{aligned}
\rho_{g,t}
&=\operatorname{logit}^{-1}
\left[\operatorname{logit}(\rho_{g,0})+z_{\rho,t}\right],\\
z_{\rho,t+1}
&=z_{\rho,t}+\sigma_\rho\epsilon_{t+1},
\qquad \epsilon_{t+1}\sim\mathcal N(0,1).
\end{aligned}
\label{eq:app_rho}
\end{equation}
The common component maintains differences between the
age-specific baseline log-odds of ascertainment.
We select a weekly innovation standard deviation of 0.20
by comparing one-step predictive log-scores among the
candidate values 0.10, 0.15, 0.20 and 0.25, giving
$\sigma_\rho=0.20/\sqrt{7}$ at daily resolution.

In Belgium and California, case ascertainment is held fixed
between scheduled recalibrations, with a common reporting
scale in Belgium and age-specific fractions in California.
In all three applications, clinical observations provide
additional information for distinguishing changes in
transmission from changes in case detection.

\paragraph{Hospital admissions.}

Hospital observations are linked to the simulated
transitions $F^{I_2H}_{g,t}$. In England, the NHS data
include both COVID-19 admissions and diagnoses among
existing inpatients \citep{NHSEnglandHospital2020}.
The baseline observation level is
$b^{H,\mathrm{ENG}}_{g,t}
=h_gd^{H,\mathrm{ENG}}_{g,w(t)}F^{I_2H}_{g,t}$,
where $h_g$ is an age-specific scaling factor and
$d^{H,\mathrm{ENG}}_{g,w(t)}$ the weekday multiplier.

To account for serial dependence in the admission residuals,
we use a first-order autoregressive correction on the
logarithmic scale, motivated by residual diagnostics and
related approaches \citep{Meakin2022}. Defining
$e^H_{g,t-1}=\log[(Y^H_{g,t-1}+0.5)/
(b^{H,\mathrm{ENG}}_{g,t-1}+0.5)]$, we specify
\begin{equation}
\begin{aligned}
&\log(Y^H_{g,t}+0.5)\mid Z_t,Y^H_{g,t-1}
\;\dot\sim\\
&\quad\mathcal N\left(
\log(b^{H,\mathrm{ENG}}_{g,t}+0.5)
+\beta_g+\varphi_g e^H_{g,t-1},\sigma_{H,g}^{2}
\right).
\end{aligned}
\label{eq:app_hosp_ar}
\end{equation}
Here, $\beta_g$ represents observation bias,
$\varphi_g$ captures serial dependence and $\sigma_{H,g}$
controls residual variability. The offset accommodates zero
counts, while the dotted distributional symbol denotes a
continuous working likelihood for the transformed counts.

Belgium and California report aggregate hospital admissions
\citep{SciensanoOpenData2020,HHSHospitalCapacity}.
We use NB2 observation distributions with conditional means
given by the weekday-adjusted sums of simulated admissions.
In California, the admission flow from the preceding day
is used to align the simulated transitions with the HHS
reporting convention. In both applications, the NB2 size
parameter is fixed at the working value $\phi_H=45$.

\paragraph{Hospital occupancy and critical-care observations.}

In England, the available clinical occupancy series records
COVID-19 patients in mechanical-ventilation-capable beds
rather than total ICU occupancy \citep{NHSEnglandHospital2020}.
We relate changes in the observed series to changes in the
latent ICU compartment:
\begin{equation}
\begin{aligned}
m_t^{MV,\mathrm{ENG}}
&=Y_{t-1}^{MV}
+\pi_{MV}\sum_{g=1}^{3}(U_{g,t}-U_{g,t-1}),\\
Y_t^{MV}\mid Z_t,Y_{t-1}^{MV}
&\;\dot\sim\;
\mathcal N\left(
m_t^{MV,\mathrm{ENG}},
c_{MV}^{\,2}\max(Y_{t-1}^{MV},1)
\right).
\end{aligned}
\label{eq:app_mv}
\end{equation}
The parameter $\pi_{MV}$ relates changes in latent ICU
occupancy to changes in the observed series, while $c_{MV}$
controls observation variability. Both are calibrated from
surveillance data.

Belgium and California report total ICU occupancy, with
non-ICU hospital occupancy also available for California
\citep{SciensanoOpenData2020,CDPHHospitalData}.
These observations are modelled using NB2 distributions
whose conditional means are the corresponding simulated
occupancy totals, $\sum_{g=1}^{3}U_{g,t}$ and, where
available, $\sum_{g=1}^{3}H_{g,t}$.
The NB2 size parameters are retained at the working value
of 45. No weekday correction is applied to occupancy,
which represents a stock rather than an admission flow.

The resulting filtering likelihood combines three case
channels with the available clinical observations:
three age-specific admissions and mechanical-ventilation
occupancy in England, total admissions and ICU occupancy
in Belgium, and total admissions, non-ICU hospital occupancy
and ICU occupancy in California. Observed deaths are used
for the mortality calibration described in
Section~\ref{app:ca_params}, rather than as an additional
California filtering channel.

\subsection{Literature-Based Parameters and Calibration}
\label{app:calibration}

The compartmental progression and clinical parameters
are informed by \citet{Wearing2005,Bouranis2026,Knock2021}.
The mean exposed and infectious periods are three and four
days, giving $p_E=2/3$ and $p_I=1/2$ at daily resolution.
We use equal relative infectiousness in the two infectious
stages ($\xi=1$).

Hospitalisation probabilities, ICU-admission probabilities
and clinical residence times are derived from
\citet{Knock2021}, aggregated to the model age groups
using population weights for hospitalisation risks and
clinical-pathway weights for ICU admission and residence
times. The shared English and Belgian clinical reference
values are given in Table~\ref{tab:app_fixed}; the clinical
inputs for California follow the same aggregation principle,
with calibrated values reported in Section~B.3.

\begin{table}[!htbp]
\centering
\small
\caption{Common progression parameters and the clinical
reference values for England and Belgium. Age-specific
vectors are ordered 0--44, 45--64 and 65+.}
\label{tab:app_fixed}
\begin{tabular}{p{.20\linewidth}p{.43\linewidth}p{.25\linewidth}}
\toprule
Quantity & Value & Provenance\\
\midrule
$p_E,p_I$ & $2/3,1/2$ per day & \citet{Wearing2005,Bouranis2026}\\
$\pi_{H,g}^{(0)}$ & $(0.002043,0.017278,0.055498)$
& \citet{Knock2021}\\
$\pi_{U,g}^{(0)}$ & $(0.128808,0.369365,0.170446)$
& \citet{Knock2021}\\
$\delta_{H,g}^{(0)}$ & $(0.126687,0.175795,0.152301)$ per day
& Clinical durations\\
$\delta_U^{(0)}$ & $0.135455$ per day & ICU duration\\
$\xi$ & $1$ & Model assumption\\
\bottomrule
\end{tabular}
\end{table}

\paragraph{Approximate likelihood and numerical estimation.}

Following Section~3.2, stochastic transitions are replaced
by their conditional expectations during parameter
estimation. For a candidate parameter vector
$\boldsymbol\vartheta$, the deterministic trajectory
provides predicted surveillance quantities
$\widetilde m_{k,t}(\boldsymbol\vartheta)$.
The initial calibration uses the approximate
negative-binomial log-likelihood
\begin{equation}
\ell_0(\boldsymbol\vartheta)
=
\sum_{t\in\mathcal T_0}\sum_{k=1}^{K}
\log f_{\mathrm{NB2}}\left(
Y_{k,t};\widetilde m_{k,t}(\boldsymbol\vartheta),\phi_k
\right),
\label{eq:app_fit_objective}
\end{equation}
where $\mathcal T_0$ is the initial calibration period,
$K$ the number of observation channels used in calibration
and $\phi_k$ their corresponding size parameters.

The observation channels and estimated parameters depend
on the available surveillance data. In England, the
initial likelihood uses three case and three hospital
admission series ($K=6$); estimated quantities include
the initial transmission intensity, incidence and
ascertainment parameters, initial epidemic growth rate,
mean confirmation delay and observation dispersion.
In Belgium, the initial likelihood uses three case series,
aggregate admissions and ICU occupancy ($K=5$);
the initial estimates include the transmission scale,
clinical severity multipliers and the case-detection
scale. Case dispersion is subsequently estimated from the
initial residuals. In California, case and clinical
surveillance data inform the transmission, ascertainment,
reporting-delay and clinical parameters, with the
clinical observation channels described in Section~B.1.

Positive parameters are represented on the logarithmic
scale and probabilities on the logit scale, with
appropriate parameter bounds. The ridge-type penalty
in Equation~8 is
\begin{equation}
\mathcal P(\boldsymbol\vartheta)
=\frac12\sum_j
\frac{(\vartheta_j-\vartheta_j^{\mathrm{ref}})^2}
{\sigma_j^2},
\label{eq:app_regularisation}
\end{equation}
where the sum extends over the regularised parameters,
$\vartheta_j^{\mathrm{ref}}$ is the reference value and
$\sigma_j$ controls the strength of regularisation.
Initial reference values are informed by published
estimates or set to zero on the optimisation scale
when no information is available. During recalibration,
previously estimated values provide the reference.
The objective in Equation~8 is minimised using L-BFGS-B
\citep{Byrd1995}. Multiple initialisations and parameter
bounds are used to assess numerical convergence, which
does not by itself establish statistical identifiability.

\paragraph{Calibration schedule and parameter updates.}

Parameter estimation is performed using the same two-stage
schedule in England, Belgium and California, as shown
in Table~\ref{tab:app_common_windows}.

\begin{table}[!htbp]
\centering
\small
\caption{Common calibration schedule for England, Belgium
and California.}
\label{tab:app_common_windows}
\begin{tabular}{lcc}
\toprule
Stage & Observation period & Effective from\\
\midrule
Initial calibration & 10 Sep--11 Oct 2020 & 12 Oct 2020\\
Recalibration & 9 Nov--6 Dec 2020 & 7 Dec 2020\\
\bottomrule
\end{tabular}
\end{table}

The initial estimates are used for the first four
intervention decisions. Selected clinical and observation
parameters are updated before the fifth decision.
The initial transmission scale and compartmental progression
probabilities are retained. The updates accommodate changes
in observable epidemic conditions while regularising the
parameter estimates towards previously calibrated values.
For England and Belgium, a candidate update is accepted
if optimisation converges to an admissible solution and
improves the penalised objective.

Parameter estimation and subsequent recalibration use the
surveillance information available within the corresponding
calibration periods. In counterfactual evaluation, any
subsequent online parameter update uses observations
generated under the implemented policy, rather than
future historical observations.

\subsection{Parameter Estimates and Calibration Diagnostics}

\paragraph{Initial estimates.}

Table~\ref{tab:app_archived_initial} reports the initial
transmission and case observation parameters for England,
Belgium and California. England initially uses the clinical
reference probabilities in Table~\ref{tab:app_fixed}
without fitted severity adjustments.

\begin{table}[!htbp]
\centering
\small
\caption{Initial transmission and observation parameters
for the three applications. Values indexed by $g$ are ordered
by increasing age. For California, the delay mean reported is
that of the discretised distribution; for England and Belgium,
the reported values are the input Gamma means. Dashes
indicate quantities not separately reported for the initial fit.}
\label{tab:app_archived_initial}
\begin{tabular}{p{.43\linewidth}ccc}
\toprule
Parameter & England & Belgium & California\\
\midrule
Initial transmission scale $q_0$
& 0.043422 & 0.080107 & 0.030747\\
$\rho_{0,1}$ & 0.162285 & 0.2405 & 0.1408\\
$\rho_{0,2}$ & 0.339668 & 0.2405 & 0.1942\\
$\rho_{0,3}$ & 0.270383 & 0.2405 & 0.2515\\
Case NB2 size, group 1 & 20.585844 & 15.9523 & 97.96\\
Case NB2 size, group 2 & 20.585844 & 15.9523 & 80.04\\
Case NB2 size, group 3 & 20.585844 & 15.9523 & 50.64\\
Initial-fit hospital NB2 size
& 8.204200 & 45 (fixed) & --\\
Initial-fit ICU NB2 size & -- & 45 (fixed) & --\\
Mean confirmation delay (days)
& 12.0 & 6.0 (fixed) & 7.673\\
\bottomrule
\end{tabular}
\end{table}

For England, the estimated initial incidence scales
are $(61312.60,12396.22,7898.25)$, with a prehistory growth
rate of 0.00892 per day. Three optimisation runs yielded
objective values of approximately 895.480, 895.480 and
1089.419, supporting numerical stability across the first
two runs but not establishing uniqueness. The fitted
mean confirmation delay reaches its upper bound of
12 days, suggesting potential confounding between
incidence, detection and confirmation delay.

\paragraph{Observation-model calibration.}

The calibrated coefficients of the English hospital
admission model (Equation~\ref{eq:app_hosp_ar}) are
given in Table~\ref{tab:app_eng_obs_coeff}.

\begin{table}[!htbp]
\centering
\small
\caption{England: conditional hospital-admission observation
parameters.}
\label{tab:app_eng_obs_coeff}
\begin{tabular}{lccc}
\toprule
Age group & $\beta_g$ & $\varphi_g$ & $\sigma_{H,g}$\\
\midrule
0--44 & 0.0073 & 0.3014 & 0.0945\\
45--64 & 0.0046 & 0.5891 & 0.0986\\
65+ & $-0.0278$ & 0.6964 & 0.0961\\
\bottomrule
\end{tabular}
\end{table}

The positive autoregressive coefficients indicate
persistent discrepancies in admissions, especially
in the oldest age group. The corresponding
mechanical-ventilation parameters are $\pi_{MV}=0.5104$
and $c_{MV}=0.8413$. The aggregate clinical observation
models in Belgium and California retain the fixed NB2
size parameters specified in Section~B.1.

\paragraph{Clinical and observation parameter updates.}

During recalibration, the English clinical reference
probabilities are adjusted using age-specific
hospitalisation and ICU-admission multipliers,
together with an ICU exit-rate multiplier:
\[
\begin{aligned}
(s_{H,1},s_{H,2},s_{H,3})&=(1.4335,1.2767,1.0448),\\
(s_{U,1},s_{U,2},s_{U,3})&=(1.5000,1.5000,1.5000),\\
s_{\delta_U}&=0.9743.
\end{aligned}
\]
All three ICU-admission multipliers reach their imposed
upper bound of 1.5, suggesting potential limitations in
their identifiability.

In Belgium, the hospitalisation and ICU-admission
multipliers and the common case-detection fraction
are reported in Table~\ref{tab:app_be_updates}.
The penalised objective decreases from 35.5869 to 34.6792,
satisfying the acceptance criterion.

\begin{table}[!htbp]
\centering
\small
\caption{Belgium: initial and updated clinical scaling
factors and case-detection parameters.}
\label{tab:app_be_updates}
\begin{tabular}{lcc}
\toprule
Parameter & Initial calibration & Recalibration\\
\midrule
Hospitalisation multiplier & 0.9187 & 1.0970\\
ICU-admission multiplier & 1.5274 & 1.3542\\
Baseline $\rho$ & 0.2405 & 0.2236\\
\bottomrule
\end{tabular}
\end{table}

The corresponding Californian clinical and observation
parameter estimates are reported in
Table~\ref{tab:ca_parameters}. The estimated
transmission scale is a calibration parameter and
should not be confused with the filtered transmission
intensity at the first intervention decision.

\begin{table}[!htbp]
\centering
\small
\caption{California: initial and updated clinical and
observation parameters. Age-specific vectors are ordered
0--49, 50--64 and 65+. Delay means refer to the
discretised delay distribution.}
\label{tab:ca_parameters}
\begin{tabular}{p{.24\linewidth}p{.31\linewidth}p{.31\linewidth}}
\toprule
Parameter & Initial calibration & Recalibration\\
\midrule
$\rho_g$ & $(0.1408,0.1942,0.2515)$
& $(0.1230,0.1683,0.2279)$\\
$\phi_g^C$ & $(97.96,80.04,50.64)$
& $(22.53,21.23,19.63)$\\
$\pi_{H,g}$ & $(0.004736,0.023698,0.077359)$
& $(0.003386,0.016869,0.054395)$\\
$\pi_{U,g}$ & $(0.171493,0.263032,0.121145)$
& $(0.174672,0.273930,0.121916)$\\
$\delta_{H,g}$ & $(0.141507,0.172424,0.148246)$
& $(0.125148,0.152878,0.131181)$\\
$\delta_U$ & 0.082237 & 0.084547\\
Mean discretised delay (days) & 7.673 & 7.579\\
\bottomrule
\end{tabular}
\end{table}

All estimates are conditional on the specified epidemic
and observation models. Changes in clinical and
ascertainment parameters should not be interpreted
as independent causal estimates of changes in severity
or testing coverage.

\subsection{Clinical Mortality Calibration}
\label{app:ca_params}

As discussed in Section~A.4, the conditional mortality
probabilities are informed by the English age-specific
clinical estimates of \citet{Knock2021}.
For California, the reference probabilities are adapted
to the corresponding age groups. A common logit offset
is estimated within each clinical regime using the
event-date mortality observations available for
calibration. For an age group $g$ and clinical pathway
$k\in\{I_2,H,U\}$, the fitted probability is
\begin{equation}
\omega_{g}^{k}
=\operatorname{logit}^{-1}\left[
\operatorname{logit}(\omega_{g}^{k,(0)})+\kappa
\right],
\label{eq:app_mortality_offset}
\end{equation}
where $\omega_{g}^{k,(0)}$ denotes the adapted reference
probability and $\kappa$ is the regime-specific fitted
offset. This preserves the differences in log-odds
between age groups and clinical pathways. The mortality
calibration uses the event-date death counts and the
same regularised NB2 working-likelihood framework
described in Section~B.2.

\section{Particle Filtering and Calibration Diagnostics}
\label{app:filtering}

\subsection{Sequential Monte Carlo Algorithm}

We describe the bootstrap particle filter used
to approximate the filtering distribution in
Equation~9 of the main manuscript
\citep{DoucetJohansen2011}.

Let $K_{\widehat{\boldsymbol\vartheta}}$
denote the transition kernel of the augmented
epidemic state and
$g_{\widehat{\boldsymbol\vartheta}}$
the observation likelihood specified in
Section~\ref{app:obs_distributions}.
Conditional on the calibrated parameters,
the filtering recursion is
\begin{equation}
\begin{aligned}
b_t(dz)
\propto{}&
g_{\widehat{\boldsymbol\vartheta}}
(\mathbf Y_t\mid z,\mathbf Y_{1:t-1})\\
&\times
\int
K_{\widehat{\boldsymbol\vartheta}}
(dz\mid z',a_{t-1})
b_{t-1}(dz').
\end{aligned}
\label{eq:app_filter_recursion}
\end{equation}

We approximate this distribution using
$P$ weighted particles:
\begin{equation}
\widehat b_t(dz)
=
\sum_{i=1}^{P}
w_t^{(i)}
\delta_{Z_t^{(i)}}(dz),
\qquad
\sum_{i=1}^{P}w_t^{(i)}=1,
\label{eq:epi_particles}
\end{equation}
where $Z_t^{(i)}$ is a realisation of the
augmented state and $w_t^{(i)}$ its
normalised importance weight.

\paragraph{Initialisation and prediction.}

Particles are initialised from the calibrated
epidemic model and inferred initial conditions.
Each particle contains the compartmental
states, latent transmission and detection
processes, and histories required by the
observation model.

At each subsequent day, particles are
propagated according to
\begin{equation}
Z_t^{(i)}
\sim
K_{\widehat{\boldsymbol\vartheta}}
\left(
\cdot\mid Z_{t-1}^{(i)},a_{t-1}
\right).
\label{eq:app_pf_predict}
\end{equation}
The propagation jointly updates the
epidemic compartments, stochastic latent
processes and delayed-observation histories.

\paragraph{Observation update.}

Following prediction, each particle receives
an importance weight based on the latest
surveillance observations:
\begin{equation}
\widetilde w_t^{(i)}
=
w_{t-1}^{(i)}
g_{\widehat{\boldsymbol\vartheta}}
\left(
\mathbf Y_t\mid
Z_t^{(i)},\mathbf Y_{1:t-1}
\right).
\label{eq:app_pf_unnormalised}
\end{equation}
The preceding weights equal $1/P$ if
resampling was performed after the previous
observation update.

To avoid numerical underflow, weights are
computed on the logarithmic scale and
normalised as
\begin{equation}
w_t^{(i)}
=
\exp\left[
\widetilde\ell_t^{(i)}
-
\operatorname{logsumexp}_{j=1}^{P}
\left(\widetilde\ell_t^{(j)}\right)
\right],
\label{eq:app_pf_weights}
\end{equation}
where
$\widetilde\ell_t^{(i)}
=\log\widetilde w_t^{(i)}$.

\paragraph{Resampling.}

Particle-weight degeneracy is monitored
using the effective sample size
\begin{equation}
\operatorname{ESS}_t
=
\frac{1}
{\sum_{i=1}^{P}(w_t^{(i)})^2}.
\label{eq:app_pf_ess}
\end{equation}

When the ESS falls below the prescribed
threshold, systematic resampling is applied.
Ancestor particles are selected according
to their normalised weights and the
resulting particles receive equal weights.

Resampling preserves each complete augmented
state, including its epidemic compartments,
latent processes and observation histories,
thereby retaining their joint dependence.

\paragraph{State estimation.}

Posterior expectations are approximated by
\begin{equation}
\mathbb E
\left[
h(Z_t)\mid
\mathbf Y_{1:t},a_{0:t-1}
\right]
\approx
\sum_{i=1}^{P}
w_t^{(i)}h(Z_t^{(i)}).
\label{eq:app_pf_expectation}
\end{equation}

The same filtering procedure is applied
under historical and counterfactual
interventions, using the corresponding
action sequence and surveillance observations.
The resulting uncertainty estimates are
conditional on the calibrated parameters;
uncertainty in those parameter estimates
is not propagated by the particle filter.

\paragraph{Belgian filtering diagnostics.}

\begin{figure}[!htbp]
\centering
\paperfigure[
width=.98\linewidth,
height=.40\textheight,
keepaspectratio
]{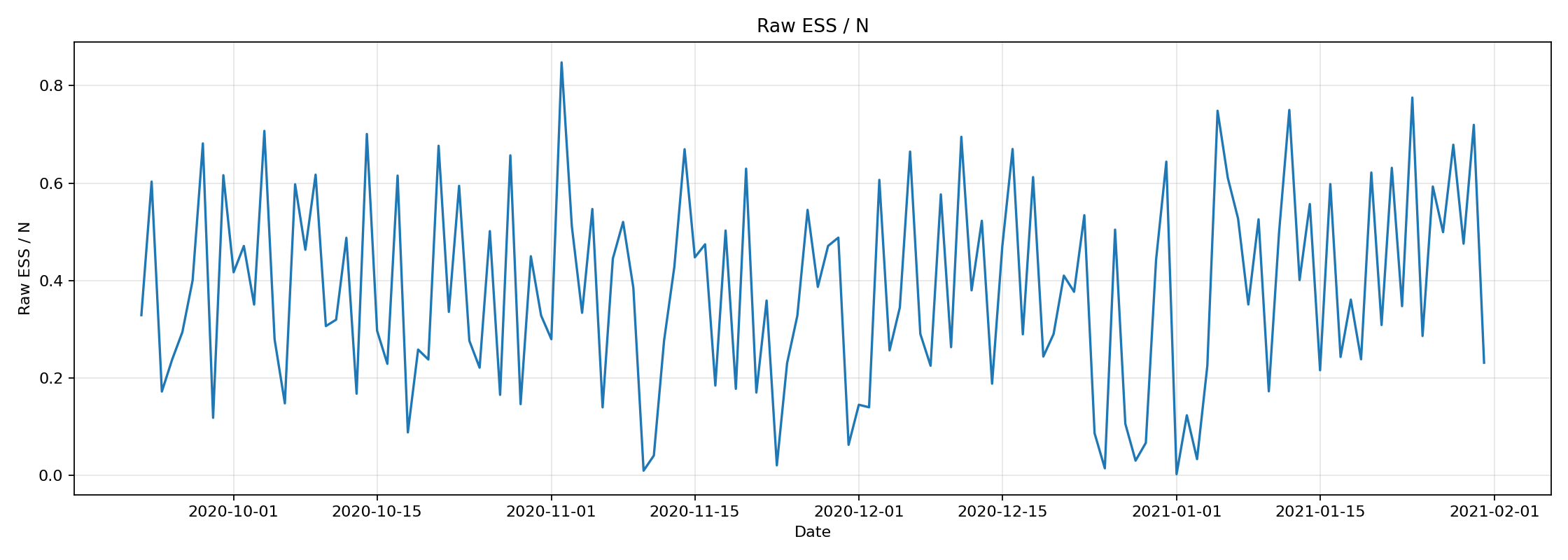}

\caption{Belgium: daily effective sample
size (ESS), normalised by the number
of particles, before resampling.
The diagnostic illustrates changes
in particle-weight concentration
during the assimilation of historical
epidemiological surveillance data.
Lower ESS values indicate greater
weight degeneracy and motivate
systematic resampling.}
\label{fig:pf_ess_belgium}
\end{figure}

\begin{figure}[!htbp]
\centering
\paperfigure[
width=.98\linewidth,
height=.40\textheight,
keepaspectratio
]{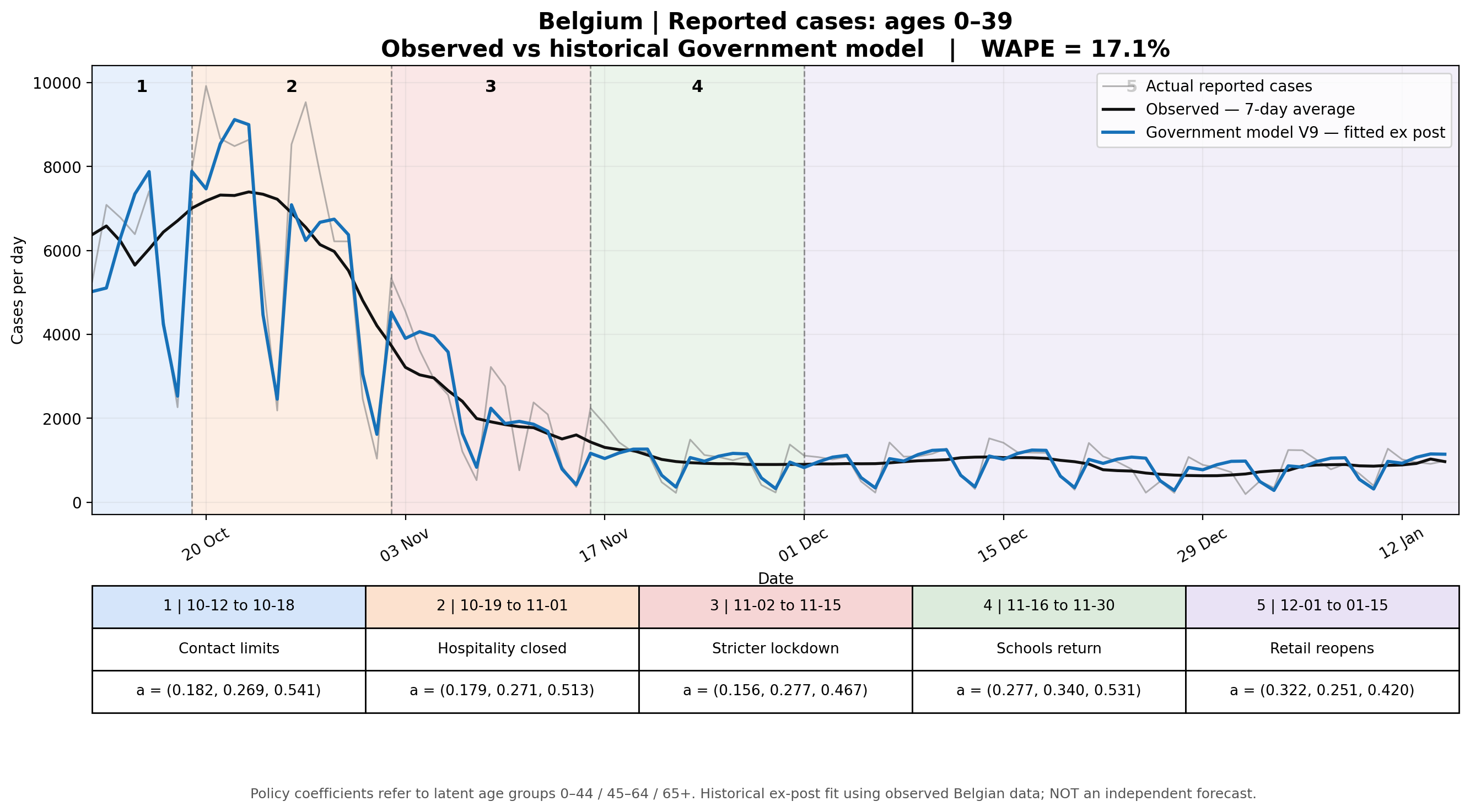}

\caption{Belgium: observed and model-fitted
daily confirmed COVID-19 cases for individuals
aged 0--39 years, from 12 October 2020 to
15 January 2021. Grey lines represent the
observed daily counts, the black line their
seven-day moving average, and the blue line
the historical Government model fitted
ex post. Shaded regions indicate the five
reconstructed Government intervention
regimes and their corresponding age-specific
contact multipliers. The in-sample weighted
absolute percentage error (WAPE) is 17.1\%.
Observed cases are obtained from
Sciensano \citep{SciensanoOpenData2020}.}
\label{fig:app_belgium_cases_fit}
\end{figure}

Figure~\ref{fig:pf_ess_belgium} presents
the daily normalised effective sample size
for Belgium. The ESS exhibits substantial
variation, with frequent resampling and
occasional pronounced reductions indicating
strong concentration of particle weights.
These episodes highlight the challenges
of assimilating the Belgian surveillance
observations, although the filter does not
exhibit uniformly low ESS throughout the
period. 
Despite these occasional reductions in ESS,
systematic resampling allows the filter to
continue assimilating observations effectively.
Figure~\ref{fig:app_belgium_cases_fit} also shows good
descriptive agreement between the fitted and observed
case counts for the surveillance age group 0--39.

Figure~\ref{fig:app_belgium_cases_fit}
illustrates the historical fit for the
Belgian surveillance age group 0--39 years.
The model reproduces the pronounced
decline in reported cases during November
and the subsequent lower incidence levels
throughout December and early January.
Importantly, it also captures much of
the short-term variation in daily
observations, including recurring peaks
and troughs associated with weekly
reporting patterns. This indicates that
the weekday multipliers incorporated
in the observation model successfully
represent a substantial component of
the systematic reporting fluctuations,
rather than attributing them entirely
to changes in epidemic transmission.
The resulting WAPE of 17.1\% indicates
a good descriptive fit for this age group.

\paragraph{California filtering diagnostics.}

\begin{figure}[!htbp]
\centering
\paperfigure[
width=.98\linewidth,
height=.40\textheight,
keepaspectratio
]{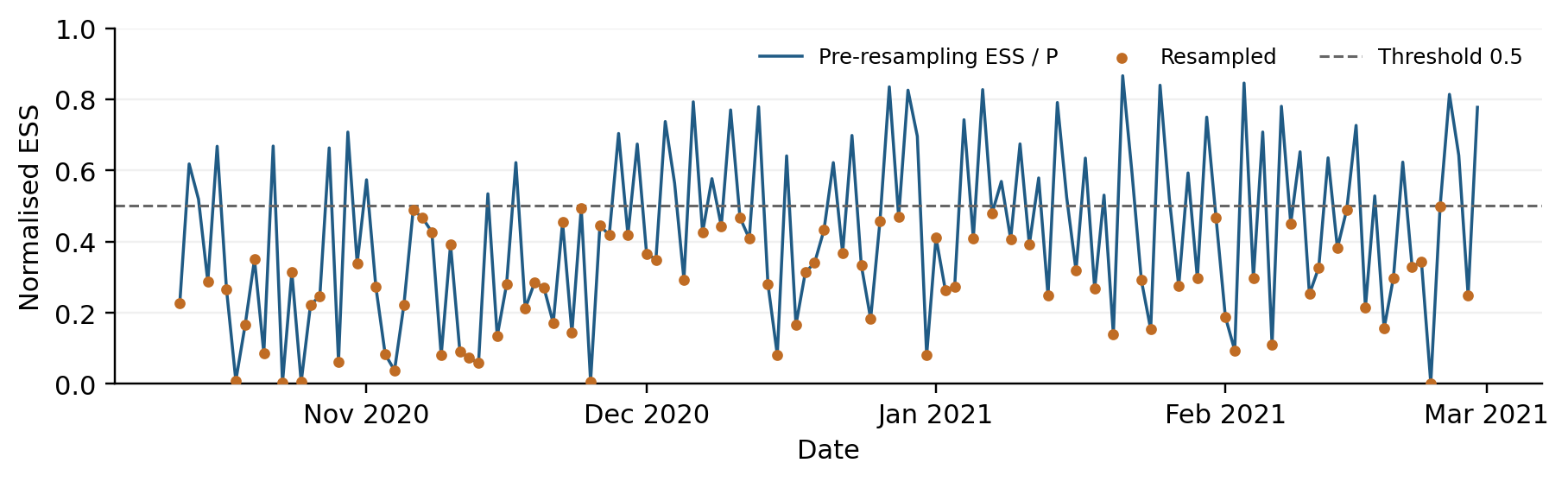}
\caption{California: daily normalised effective
sample size (ESS) before resampling, from
12 October 2020 to 28 February 2021.
The dashed line indicates the resampling
threshold of 0.5.}
\label{fig:ca_ess}
\end{figure}

Figure~\ref{fig:ca_ess} presents the daily normalised
effective sample size for California. The median
normalised ESS is 0.408, with systematic resampling
performed on 91 of the 140 days.
The ESS exhibits considerable temporal variation,
reflecting changes in particle-weight concentration
during the assimilation of surveillance observations.

\begin{figure}[!htbp]
\centering
\paperfigure[
width=.98\linewidth,
height=.70\textheight,
keepaspectratio
]{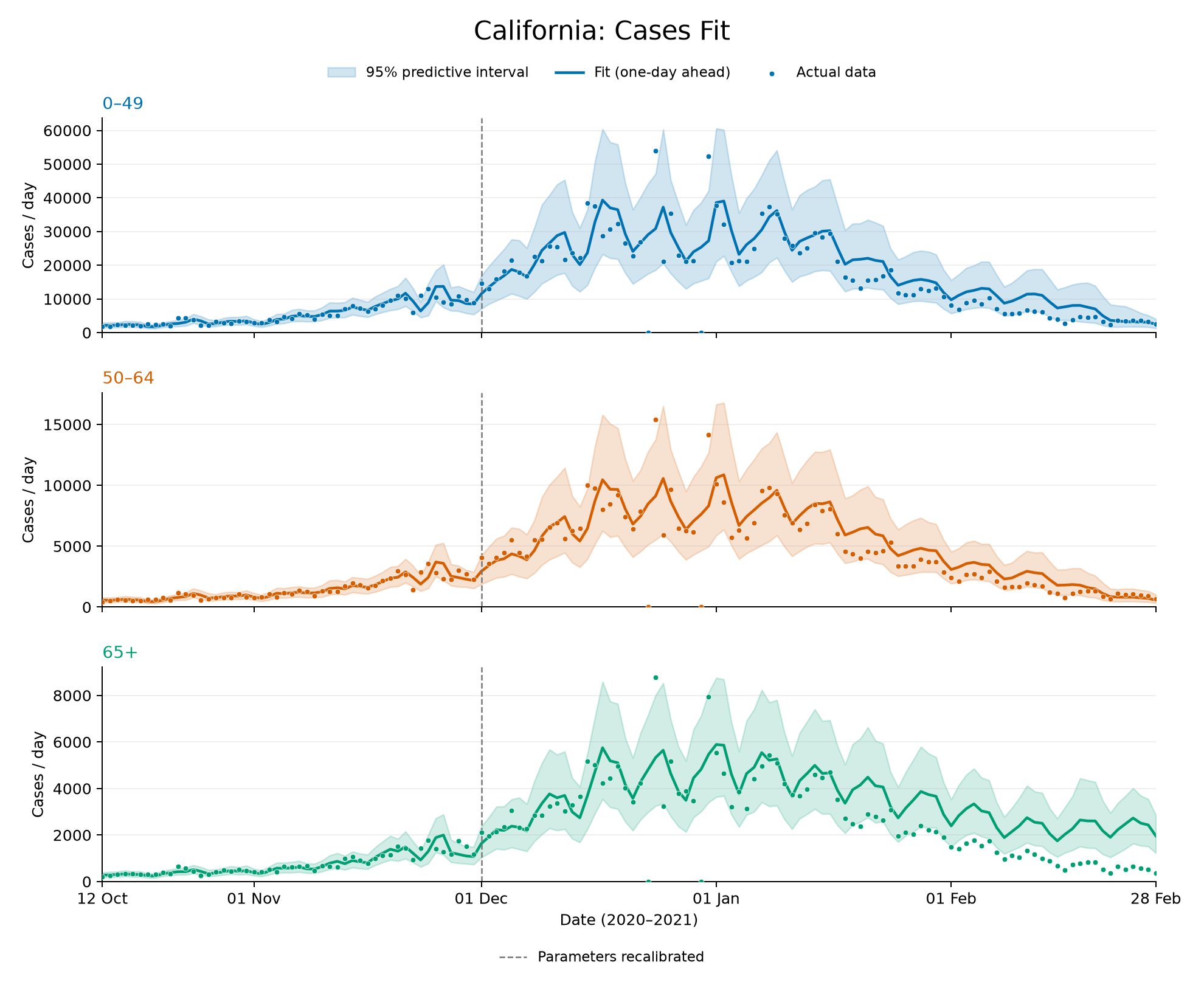}
\caption{California: observed and model-fitted
daily confirmed COVID-19 cases, by age group.
Points represent observed surveillance counts,
solid lines the model predictions and shaded
regions the 95\% predictive intervals.}
\label{fig:ca_hist_fit}
\end{figure}

Figure~\ref{fig:ca_hist_fit} compares the fitted
daily confirmed cases with the observed surveillance
counts across the three age groups in California.

\section{Government Contact Reconstruction and Reinforcement-Learning Implementation}
\label{app:rl_algorithm}

\subsection{Reconstruction of Historical Government Interventions}
\label{app:rl_government_budget}

The age-specific intervention multipliers reported in
Table~1 of the main manuscript are reconstructed using
country-specific contact information and documented
government restrictions. Where empirical contact
matrices are available, the multipliers are obtained
by projecting these matrices onto the intervention-dependent
contact structure in Equation~2 of the main manuscript.

Let $C_t^G$ denote the empirical contact matrix
associated with the government restrictions in
force at time $t$. We estimate the corresponding
intervention multipliers by minimising the
population-weighted discrepancy
\begin{equation}
\widehat a_t^G
=
\arg\min_{a\in(0,1]^3}
\frac{
\sum_{g,h}
\left[
N_g\bigl(C_{gh}(a)-C_{gh,t}^G\bigr)
\right]^2
}{
\sum_{g,h}(N_g C_{gh,t}^G)^2
}.
\label{eq:app_government_projection}
\end{equation}
The population weights account for differences
in the total number of contacts contributed by
each age group. The minimisation is performed
over continuous intervention multipliers, allowing
the historical contact patterns to be represented
without imposing the discrete action grid used
for reinforcement learning.

The empirical matrices are constructed from the
country-specific contact sources described in
Section~2.2 of the main manuscript. The intervention calendars are informed by documented
government restrictions in England
\citep{UKGovernment2020,UKGovernmentNov2020,UKGovernmentWinter2020,UKGovernmentTier4Dec2020,UKGovernment2021},
Belgium
\citep{BelgiumOctober2020,BelgiumOctober19,BelgiumNovember2020,BelgiumDecember2020}
and California
\citep{CaliforniaEmergencyBrake2020,CaliforniaLimitedStayHome2020,CaliforniaRegionalStayHome2020,CaliforniaReopening2021}. Where direct survey
observations are unavailable, the corresponding
intervention calendar informs the contact
reconstruction. Estimated multipliers are held
constant within each historical intervention
regime. Their cumulative social cost is then
calculated using Equations~12 and~13 of the main manuscript.

\subsection{Belief Representation and Numerical Implementation}
\label{app:rl_belief}

The DDQN input is constructed from the weighted
particle approximation in
Equation~\ref{eq:epi_particles}. For particle $i$
and age group $g$, we extract the normalised
epidemiological features
\begin{equation}
\mathbf v_{g,t}^{(i)}
=
\left(
\frac{S_{g,t}^{(i)}}{N_g},
\frac{E_{1,g,t}^{(i)}+E_{2,g,t}^{(i)}}{N_g},
\frac{I_{1,g,t}^{(i)}+I_{2,g,t}^{(i)}}{N_g},
\frac{H_{g,t}^{(i)}}{N_g},
\frac{U_{g,t}^{(i)}}{N_g},
\frac{q_{g,t}^{(i)}}{q_0}
\right).
\label{eq:app_rl_age_features}
\end{equation}
Population compartments are scaled by their
corresponding population sizes, while transmission
intensity is normalised by its reference value.

For each component $k$ of $\mathbf v_{g,t}^{(i)}$,
the posterior mean and standard deviation are
estimated from the weighted particles:
\begin{equation}
\begin{aligned}
\widehat\mu_{g,k,t}
&=
\sum_{i=1}^{P}
w_t^{(i)}v_{g,k,t}^{(i)},\\
\widehat\sigma_{g,k,t}
&=
\left[
\sum_{i=1}^{P}
w_t^{(i)}
\left(
v_{g,k,t}^{(i)}-\widehat\mu_{g,k,t}
\right)^2
\right]^{1/2}.
\end{aligned}
\label{eq:app_rl_posterior_features}
\end{equation}

Let $\widehat b_t$ denote the particle-based
approximation of the filtering distribution $b_t$,
as defined in Equation~\ref{eq:epi_particles}.
This approximation consists of the complete set
of weighted particles and represents the joint
conditional distribution of the latent
state $Z_t$.

To obtain a finite-dimensional representation
suitable for the neural network, we introduce a
deterministic compression function $\Phi$ that
maps the weighted particle distribution to a
vector of posterior summary statistics.

Writing $\widehat{\boldsymbol\mu}_{g,t}$ and
$\widehat{\boldsymbol\sigma}_{g,t}$ for the
corresponding six-dimensional vectors of
posterior means and standard deviations, we define
\begin{equation}
\Phi(\widehat b_t)
=
\left(
\widehat{\boldsymbol\mu}_{1,t},
\widehat{\boldsymbol\sigma}_{1,t},
\ldots,
\widehat{\boldsymbol\mu}_{3,t},
\widehat{\boldsymbol\sigma}_{3,t}
\right)
\in\mathbb R^{36}.
\label{eq:app_belief_compression}
\end{equation}

When substantial discrepancies arise between
the filtering estimates and the current simulated
state, or particle weights collapse, the posterior
means supplied to the agent are replaced by the
corresponding simulated state values. Particle
states, weights and posterior standard deviations
remain unchanged. This correction is restricted to the simulation environment and is intended to prevent occasional filtering failures arising from stochastic variability from misleading the RL agent during action selection.

At decision time $t_j$, the compressed belief
is augmented with fully observable quantities,
giving the network input
\begin{equation}
s_j^{RL}
=
\left(
\Phi(\widehat b_{t_j}),
a_{j-1},
\frac{T_j}{T},
\frac{B_c-\mathcal S_{j-1}}{B_c}
\right)
\in\mathbb R^{41},
\label{eq:app_rl_state}
\end{equation}
where $T_j$ and $T$ denote the remaining and
total intervention horizons, respectively, and
$\mathcal S_{j-1}$ is the social cost already
incurred.

Unlike the latent epidemic quantities, the
previous intervention, remaining horizon and
remaining social budget are known exactly
at each decision time.

The use of posterior summary statistics as
decision-making features follows the approach
of \citet{Coquelin2008}, who construct
finite-dimensional representations of
particle-based filtering distributions for
partially observable control problems.

More generally, the use of compressed
information representations in partially
observable reinforcement learning is
motivated by the framework of
\citet{Subramanian2022}.

Although the compression function $\Phi$
does not preserve the full dependence structure
of the joint filtering distribution, it provides
a compact representation of the estimated
epidemic conditions and their associated
uncertainty.

For a given policy $\pi$ and a fixed Lagrangian
multiplier $\lambda$, the action-value function
in the belief-state formulation of the POMDP
represents the expected cumulative reward obtained
by selecting intervention $a$ under the current
belief $b$ and following policy $\pi$ thereafter
\citep{Kaelbling1998,SuttonBarto2018}:
\begin{equation}
Q_j^{\pi,\lambda}(b,a)
=
\mathbb E^\pi
\left[
\sum_{k=j}^{J} R_k^\lambda
\;\middle|\;
b_{t_j}=b,\ a_j=a
\right],
\end{equation}
where $J$ denotes the final decision period and
the terminal reward includes the health consequences
of the post-intervention evaluation period.

The optimal action-value function is defined as
\begin{equation}
Q_j^{*,\lambda}(b,a)
=
\sup_{\pi} Q_j^{\pi,\lambda}(b,a).
\end{equation}

Since the exact belief distribution is
computationally intractable, we approximate
the optimal action-value function using the
finite-dimensional network input $s_j^{RL}$
defined in Equation~\ref{eq:app_rl_state},
which combines the compressed particle-based
belief with fully observable decision-making
quantities. Accordingly, we seek to learn
an approximation of the form
\begin{equation}
Q_\theta(s_j^{RL},a)
\approx
Q_j^{*,\lambda}(b_{t_j},a).
\end{equation}

The action-value function is approximated by an
ensemble of three feed-forward neural networks.
Each network receives the 41-dimensional input
in Equation~\ref{eq:app_rl_state} and produces
64 action values, one for each admissible
intervention.

The hidden layers have widths 128, 128 and 64,
with rectified linear unit (ReLU) activations,
followed by a linear output layer. ReLU activations
allow the network to approximate nonlinear
action-value functions while facilitating gradient
propagation and mitigating the vanishing gradient
problem \citep{Glorot2011}.
The relatively compact architecture limits the
computational cost of repeated network training
at successive decision times.

To reduce sensitivity to individual network
estimates, each ensemble member is trained on
a separate bootstrap sample of the simulated
transitions, and the resulting action-value
estimates are averaged.

Training data consist of transitions
$(s_i,a_i,R_i^\lambda,s_i',\tau_i)$ generated
from simulated trajectories, where the binary termination indicator $\tau_i$ equals
one if the transition reaches the end of the
simulated episode and zero otherwise. The rewards follow
Equation~18 of the main manuscript, with the
health consequences occurring after the final
decision included in the terminal return.
We adopt an undiscounted formulation ($\gamma=1$),
since the objective is to minimise cumulative
health burden and social expenditure over a finite
horizon without assigning less importance to
outcomes occurring later in the epidemic.

During training data generation, interventions
are sampled from an exploratory policy,
allowing the agent to learn the consequences of
different interventions across a range of simulated
epidemic conditions. The DDQN subsequently learns
the action-value function from these transitions
using an off-policy learning procedure.

Let $Q_\theta$ and $Q_{\theta^-}$ denote the
online and target networks, respectively.
For each training transition, the Double
Q-learning target is
\begin{equation}
y_i
=
R_i^\lambda
+
(1-\tau_i)
Q_{\theta^-}
\left(
s_i',
\arg\max_{a'\in\mathcal A}
Q_\theta(s_i',a')
\right).
\label{eq:app_ddqn_target}
\end{equation}

The online network selects the action that
maximises its estimated action-value function,
\begin{equation}
a_i^* =
\arg\max_{a'\in\mathcal A}
Q_\theta(s_i',a').
\end{equation}
Since the action-value estimates are imperfect,
the maximisation operation tends to favour
actions whose values are overestimated.
The target network therefore provides a
separate estimate of the value of the
selected action,
\begin{equation}
Q_{\theta^-}(s_i',a_i^*).
\end{equation}
This estimate is used to construct the
learning target
\begin{equation}
y_i =
R_i^\lambda +
(1-\tau_i)Q_{\theta^-}(s_i',a_i^*).
\end{equation}
Separating action selection from value
evaluation mitigates the overestimation
bias associated with using the same
action-value estimates for both operations
\citep{VanHasselt2016}.

The parameters are fitted by minimising the
Huber loss
\begin{equation}
\mathcal J(\theta)
=
\frac{1}{|\mathcal B|}
\sum_{i\in\mathcal B}
h_\delta
\left(
Q_\theta(s_i,a_i)-y_i
\right),
\label{eq:app_ddqn_loss}
\end{equation}
where $\mathcal B$ is a training minibatch and
\begin{equation}
h_\delta(e)
=
\begin{cases}
\frac12 e^2,
& |e|\leq\delta,\\
\delta\left(|e|-\frac12\delta\right),
& |e|>\delta.
\end{cases}
\label{eq:app_huber}
\end{equation}
The quadratic region provides smooth updates
for small prediction errors, while the linear
region limits the influence of large temporal
difference errors.

Network parameters are optimised using AdamW
\citep{LoshchilovHutter2019}, with minibatch
training and periodic updates of the target
network \citep{Mnih2015}. 
Fitted Q-learning proceeds through successive
iterations, with three optimisation epochs
per iteration. Each epoch corresponds to a
complete pass through the simulated training
transitions, using minibatch gradient updates.
The number of simulated training trajectories
decreases as the remaining decision horizon
becomes shorter.

The common positive scaling constant $c$ in
Equation~17 of the main manuscript changes the
numerical magnitude of the rewards without
changing the ordering of policies for a fixed
Lagrangian multiplier.

For Monte Carlo action evaluation, initial
latent states are sampled from the full weighted
particle distribution. The simulations therefore
retain the dependence between the epidemic
compartments and latent transmission intensities,
which is not completely represented by the
marginal posterior features. Common random
numbers are used when comparing candidate
interventions to reduce Monte Carlo variability
in their estimated returns.

The multiplier updates in
Equation~16 of the main manuscript use a decreasing
step-size schedule
\begin{equation}
\eta_k
=
\frac{\eta_0}{\sqrt{k+1}},
\qquad k=0,1,\ldots,
\label{eq:app_rl_dual_settings}
\end{equation}
where $\eta_0>0$ determines the initial update
magnitude. This schedule gradually reduces the
sensitivity of the multiplier to Monte Carlo
fluctuations in estimated social expenditure.
The updates are based on independent policy
evaluations, separately from the simulations
used for network training and action selection.

Finally, policy performance is assessed using
independent simulation trajectories. The learned
policy and the historical government interventions
are evaluated from paired initial conditions,
with common random-number streams used to reduce
Monte Carlo variation in policy comparisons.
Each policy generates its own epidemic trajectory
and surveillance observations. The resulting
comparisons concern cumulative mortality,
ICU patient-days and social expenditure, with
uncertainty assessed across evaluation replicates.

\section{Additional Counterfactual Results}
\label{app:additional_results}

This appendix presents supplementary results for the
counterfactual policies examined in
Sections~5.2,
5.3 and~5.4. The clinical plots compare
health outcomes simulated under the RL policies with
historical observations. The Belgian intervention
plot instead compares the RL contact multipliers with
the reconstructed government actions. Daily clinical
trajectories are displayed from 12 October 2020 to
31 January 2021; the cumulative health outcomes
reported in the main text extend to 12 March 2021 for England and Belgium. California is evaluated through 28 February 2021.

\subsection{England: Initial Policy and Dual Iterations}
\begin{figure}[!htbp]
\centering
\paperfigure[
width=.94\linewidth,
height=.40\textheight,
keepaspectratio
]{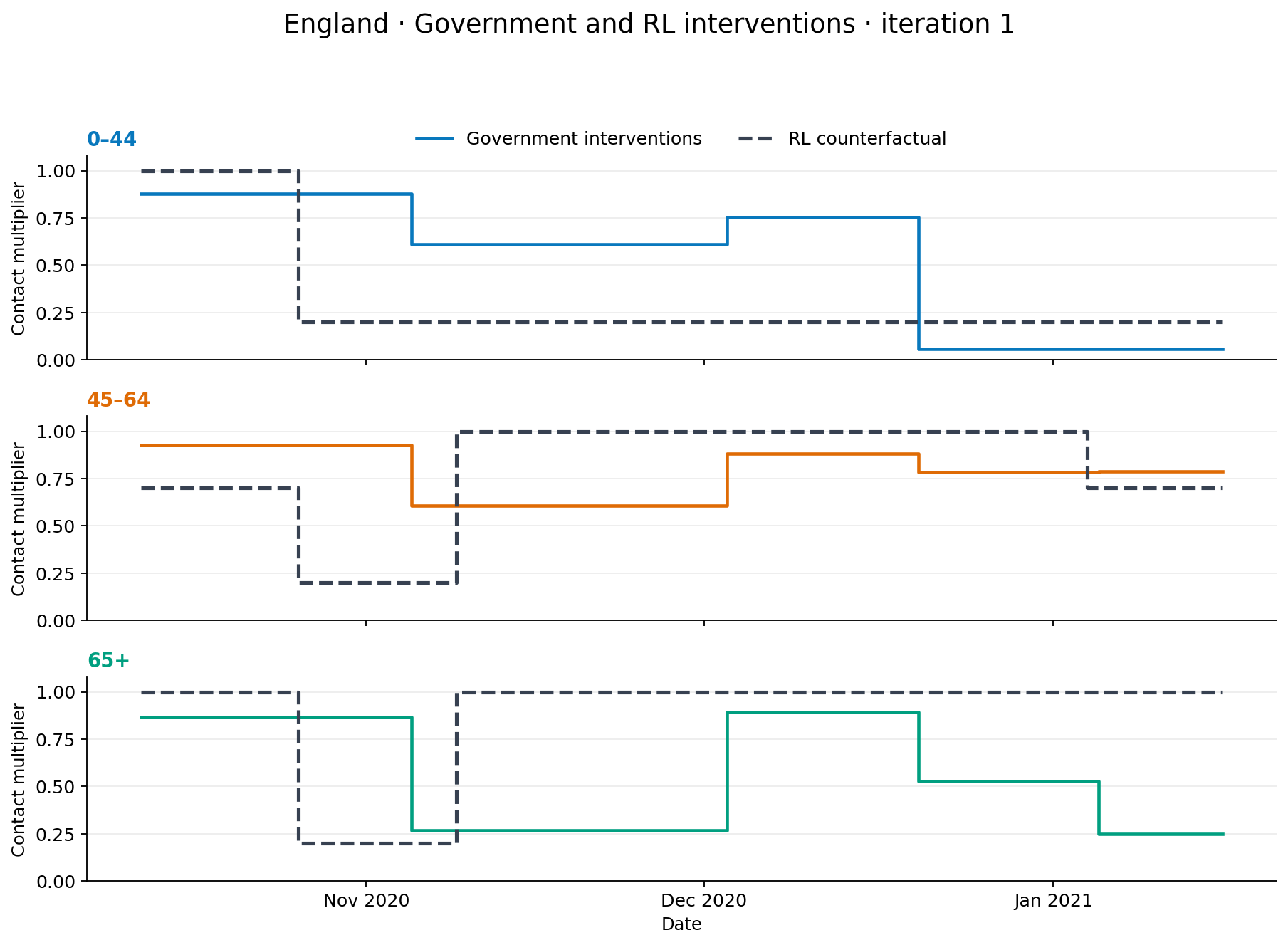}
\caption{England, first RL iteration
($\lambda=0.5000$): historical government
contact multipliers and interventions
selected by the RL policy, by age group.
Lower multipliers indicate stronger
reductions in non-household contacts.}
\label{fig:eng_iter1_actions}
\end{figure}

We examine the intervention policies obtained
at the first and tenth Lagrangian iterations,
corresponding to $\lambda=0.500$ and
$\lambda=0.875$, respectively, to investigate
how the increasing social-cost penalty affects
intervention decisions and epidemic outcomes. Figure~\ref{fig:eng_iter1_actions} compares
the interventions selected at the first
iteration with the reconstructed government
response. The RL policy introduces stronger
contact restrictions following the initial
decision, particularly among younger
individuals, while varying intervention
intensity across age groups.

\begin{figure}[!htbp]
\centering
\paperfigure[
width=.94\linewidth,
height=.40\textheight,
keepaspectratio
]{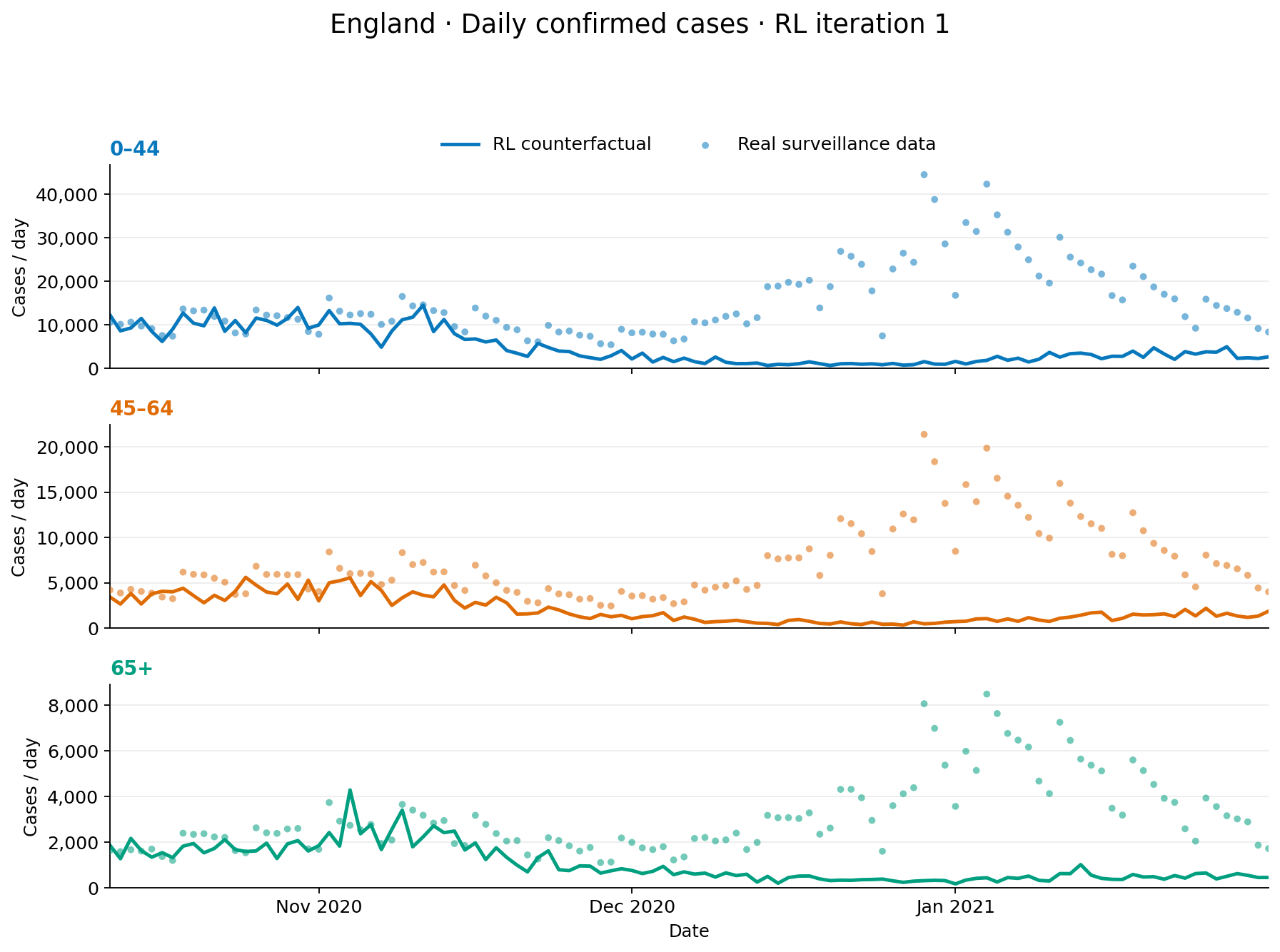}
\caption{England, first RL iteration:
simulated daily confirmed cases under
the counterfactual RL policy (solid lines)
and historically observed surveillance
counts (points), by age group.}
\label{fig:eng_iter1_cases}
\end{figure}

The resulting case trajectories are presented
in Figure~\ref{fig:eng_iter1_cases}, alongside
the observed surveillance data. Following
the introduction of stronger restrictions,
simulated incidence declines markedly
and remains below the historical observations
throughout much of the subsequent epidemic.

\begin{figure}[!htbp]
\centering
\paperfigure[
width=.94\linewidth,
height=.40\textheight,
keepaspectratio
]{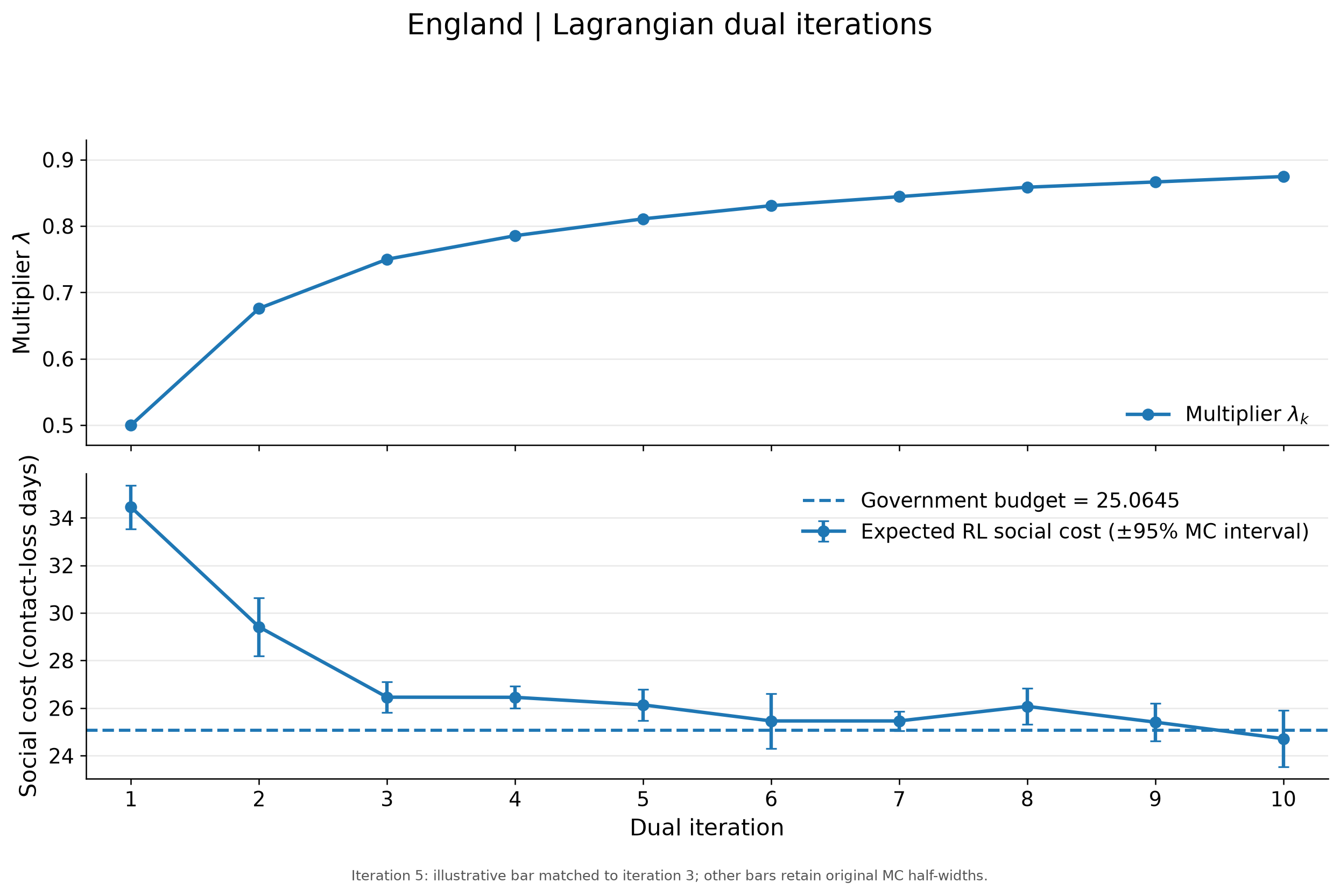}
\caption{England: evolution of the
Lagrangian multiplier (upper panel)
and estimated expected social expenditure
(lower panel) across ten dual iterations.
Error bars indicate approximate 95\%
Monte Carlo intervals, while the dashed
horizontal line represents the government
social-cost budget of 25.0645
contact-loss days.}
\label{fig:eng_dual}
\end{figure}

The evolution of the Lagrangian multiplier
and estimated expected social expenditure
is shown in Figure~\ref{fig:eng_dual}.
Across ten iterations, $\lambda$ increases
from 0.5000 to 0.875, while estimated
mean social expenditure decreases from
33.664 to 24.134 contact-loss days.
The increasing penalty progressively favours
policies involving less intensive restrictions,
bringing expenditure closer to the
government budget.

\subsection{England: Daily Mortality}

\begin{figure}[!htbp]
\centering
\paperfigure[
width=.94\linewidth,
height=.40\textheight,
keepaspectratio
]{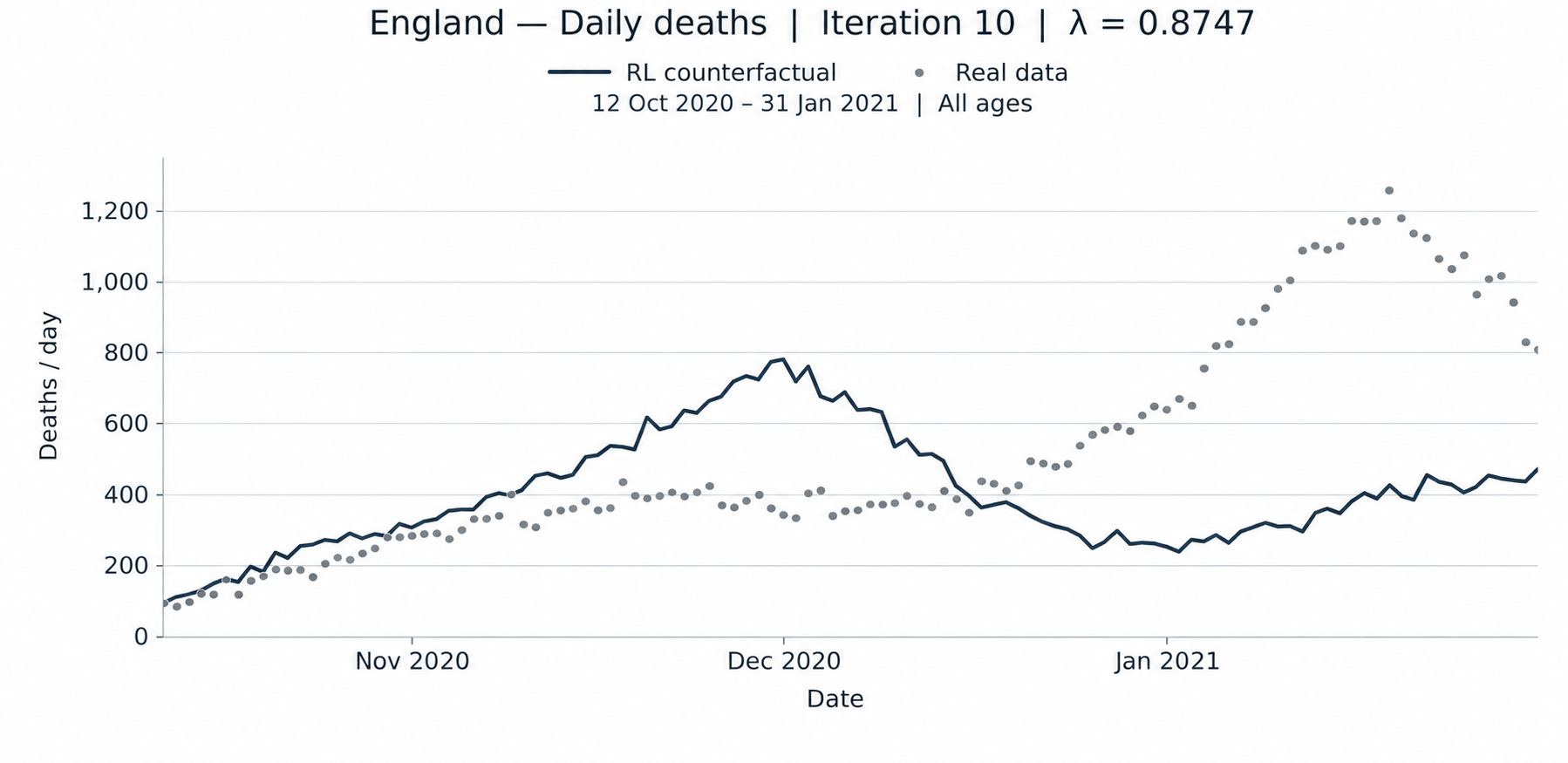}
\caption{England, tenth RL iteration
($\lambda=0.875$): simulated daily deaths
under the counterfactual RL policy (solid line)
and historically observed daily deaths (points),
across all age groups, from 12 October 2020
to 31 January 2021.}
\label{fig:app_england_daily_deaths}
\end{figure}

Figure~\ref{fig:app_england_daily_deaths}
compares daily mortality simulated under the
tenth-iteration RL policy with observed mortality
in England. The counterfactual mortality trajectory
rises through November and then declines in December,
whereas observed mortality increases sharply during
January.

\subsection{Belgium: Interventions and Clinical Outcomes}

\begin{figure}[!htbp]
\centering
\paperfigure[
width=.94\linewidth,
height=.40\textheight,
keepaspectratio
]{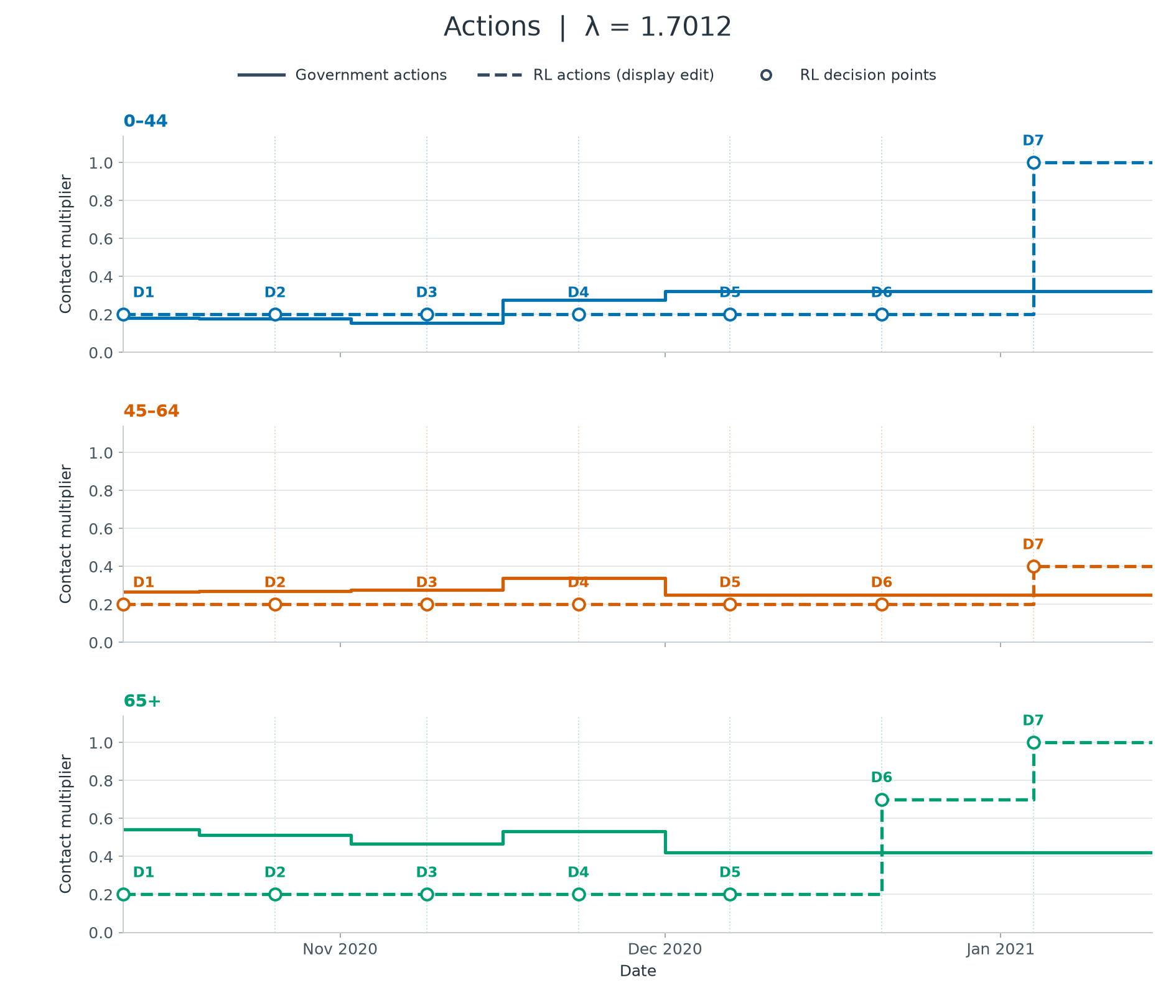}
\caption{Belgium, tenth RL iteration
($\lambda\approx1.701$): government
contact multipliers (solid lines) and
RL intervention multipliers (dashed lines),
by age group. Lower values correspond to
stronger reductions in non-household contacts.}
\label{fig:app_belgium_actions}
\end{figure}

Figure~\ref{fig:app_belgium_actions}
compares the interventions selected at the
tenth RL iteration with the reconstructed
Belgian government actions. The RL policy
maintains pronounced contact reductions in
the earlier decision periods before relaxing
them towards the end of the intervention horizon.

\begin{figure}[!htbp]
\centering
\paperfigure[
width=.94\linewidth,
height=.40\textheight,
keepaspectratio
]{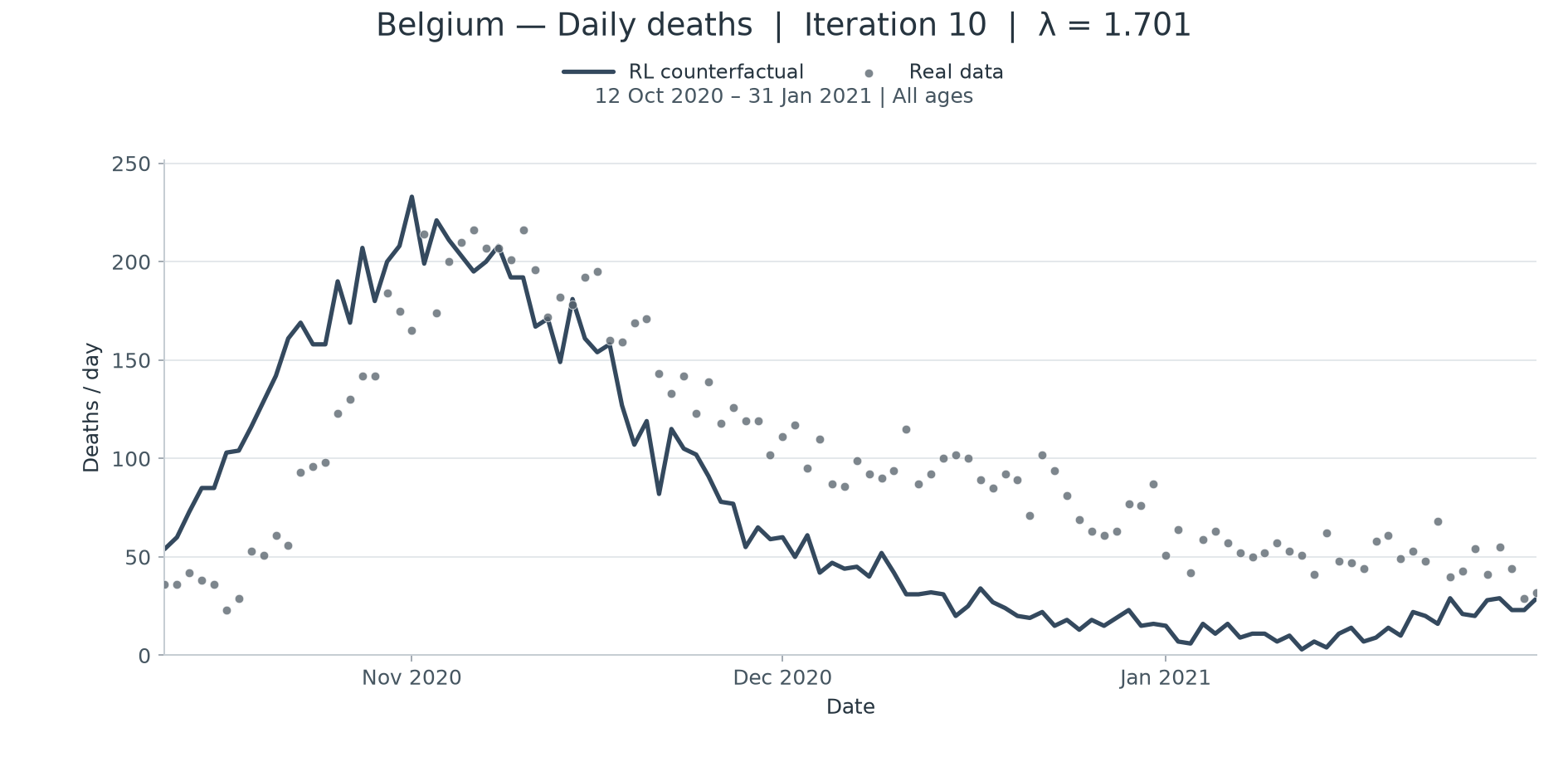}
\caption{Belgium, tenth RL iteration
($\lambda\approx1.701$): simulated daily
deaths under the counterfactual RL policy
(solid line) and historical deaths (points),
across all age groups, from 12 October 2020
to 31 January 2021.}
\label{fig:app_belgium_daily_deaths}
\end{figure}

Figure~\ref{fig:app_belgium_daily_deaths}
compares the corresponding daily mortality
trajectory under RL with observed deaths.
The RL trajectory initially rises above
the observed series but falls below it
during much of December and January.

\begin{figure}[!htbp]
\centering
\paperfigure[
width=.94\linewidth,
height=.40\textheight,
keepaspectratio
]{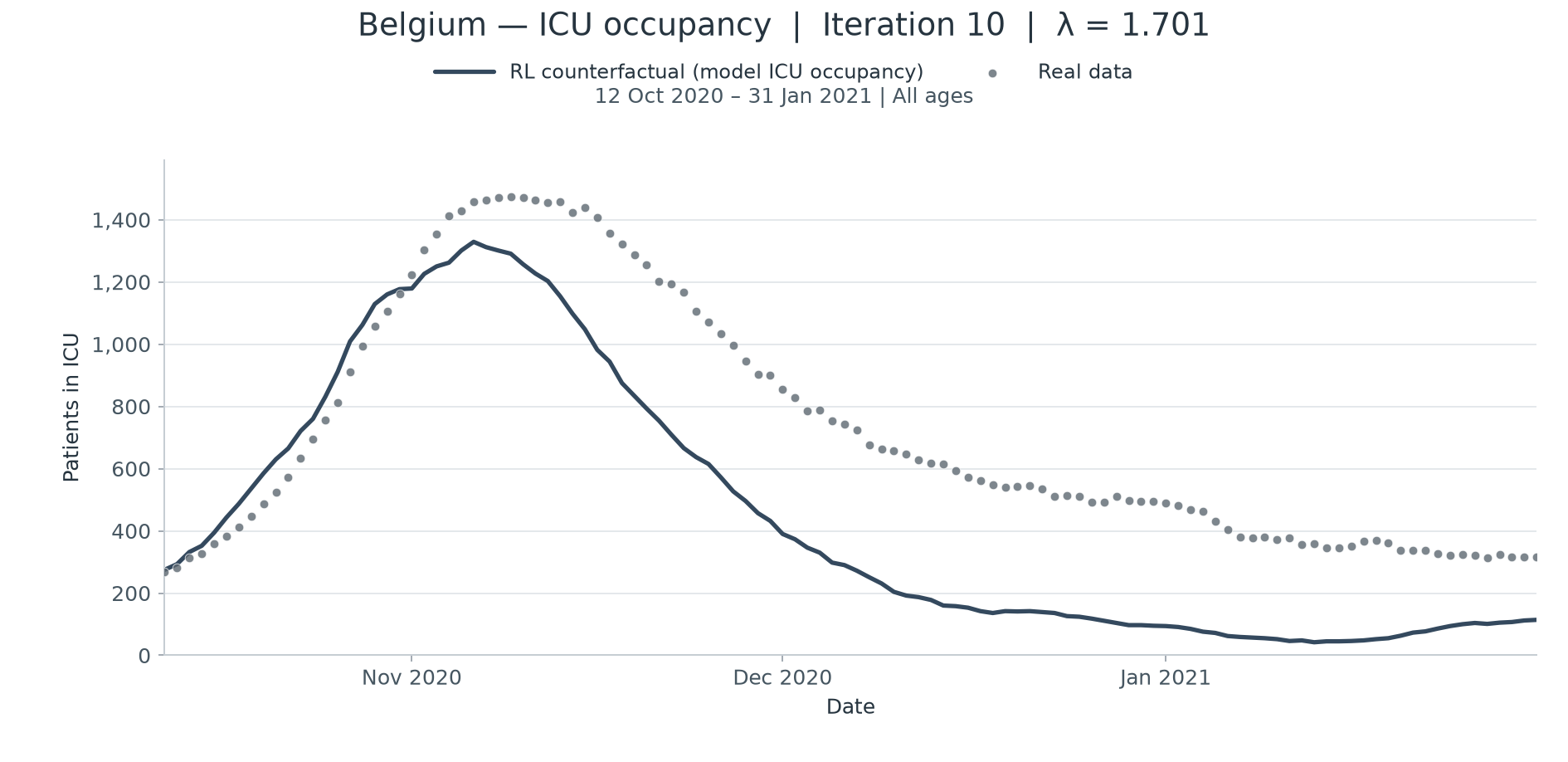}
\caption{Belgium, tenth RL iteration
($\lambda\approx1.701$): simulated
intensive-care occupancy under the RL
policy (solid line) and observed ICU
occupancy (points), across all age groups,
from 12 October 2020 to 31 January 2021.}
\label{fig:app_belgium_icu}
\end{figure}

The intensive-care comparison in
Figure~\ref{fig:app_belgium_icu}
shows that simulated occupancy under RL
declines more rapidly after the November
peak and remains below the observed ICU
census during much of the subsequent period.

The comparisons illustrate how the modelled
outcomes under the counterfactual policies
differ from the historical observations,
conditional on the fitted epidemic models
and the intervention reconstruction.

\subsection{California: Clinical Outcomes and Lagrangian Iterations}

\begin{figure}[!htbp]
\centering
\paperfigure[
width=.94\linewidth,
height=.40\textheight,
keepaspectratio
]{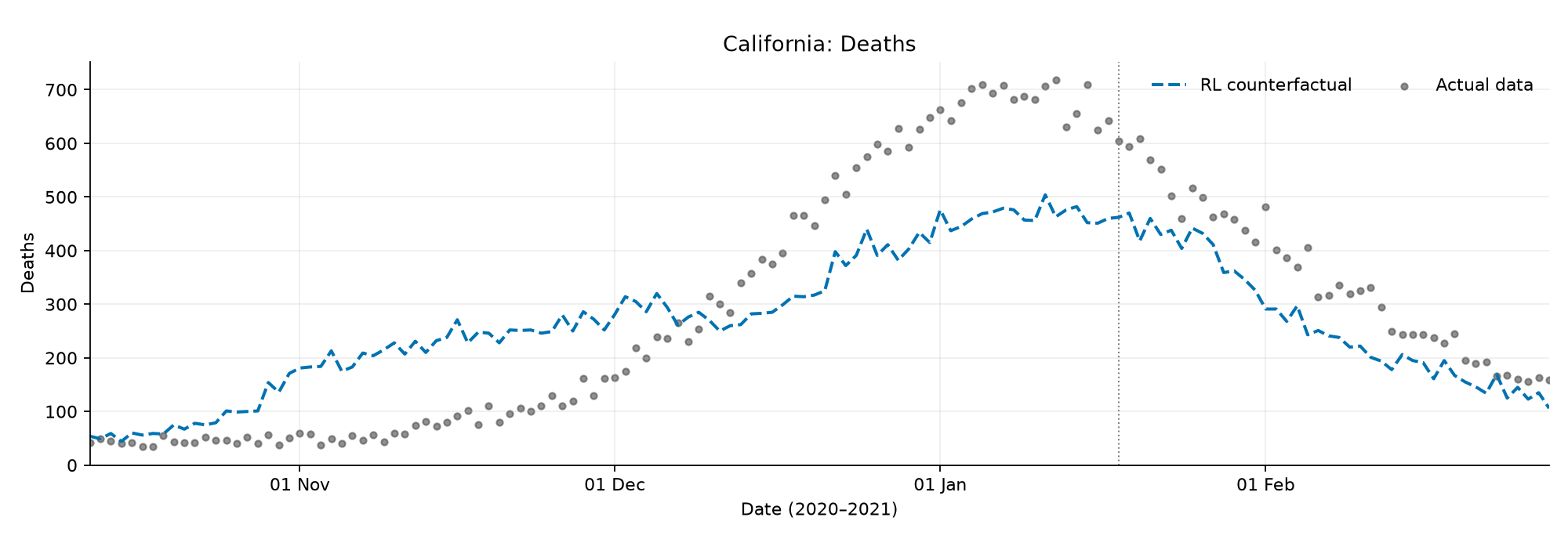}
\caption{California, twenty-fifth RL iteration:
simulated daily deaths under the RL policy
and historically observed deaths across
all age groups.}
\label{fig:ca_deaths}
\end{figure}

\begin{figure}[!htbp]
\centering
\paperfigure[
width=.94\linewidth,
height=.40\textheight,
keepaspectratio
]{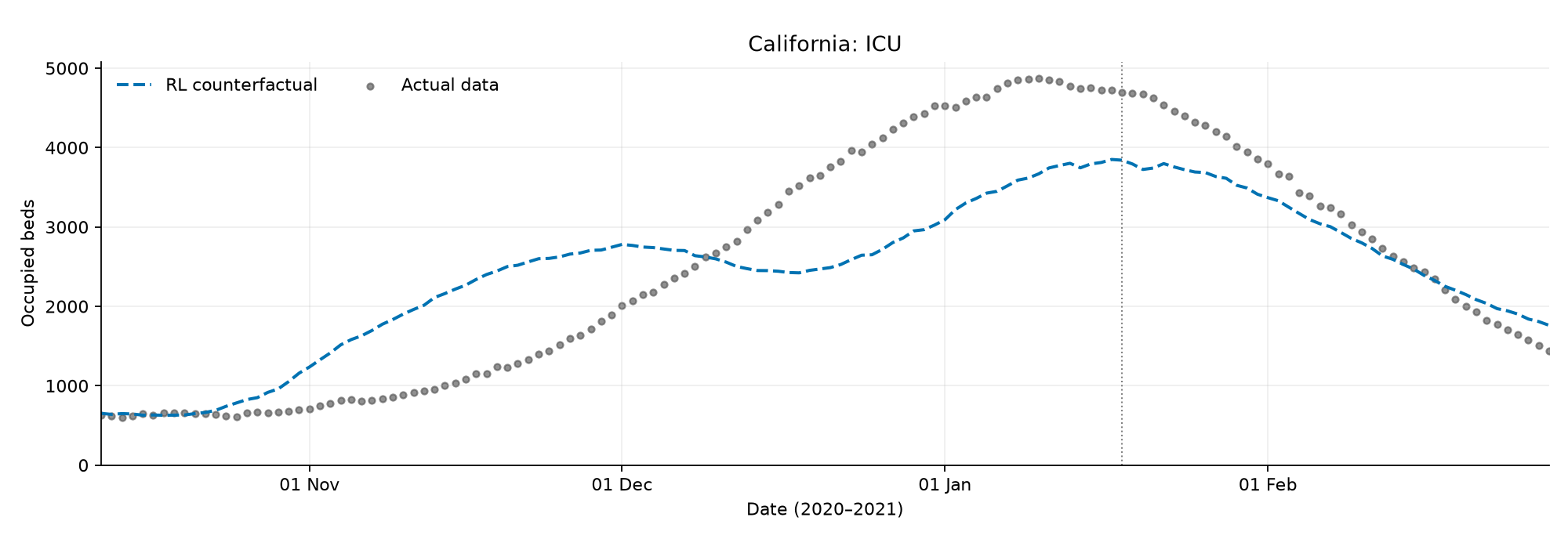}
\caption{California, twenty-fifth RL iteration:
simulated ICU occupancy under the RL policy
and historically observed ICU occupancy.}
\label{fig:ca_icu}
\end{figure}

Figures~\ref{fig:ca_deaths} and~\ref{fig:ca_icu}
compare daily mortality and intensive-care occupancy
simulated under the RL policy obtained at the
twenty-fifth Lagrangian iteration with historical
observations.

\begin{figure}[!htbp]
\centering
\includegraphics[width=.94\linewidth,keepaspectratio]
{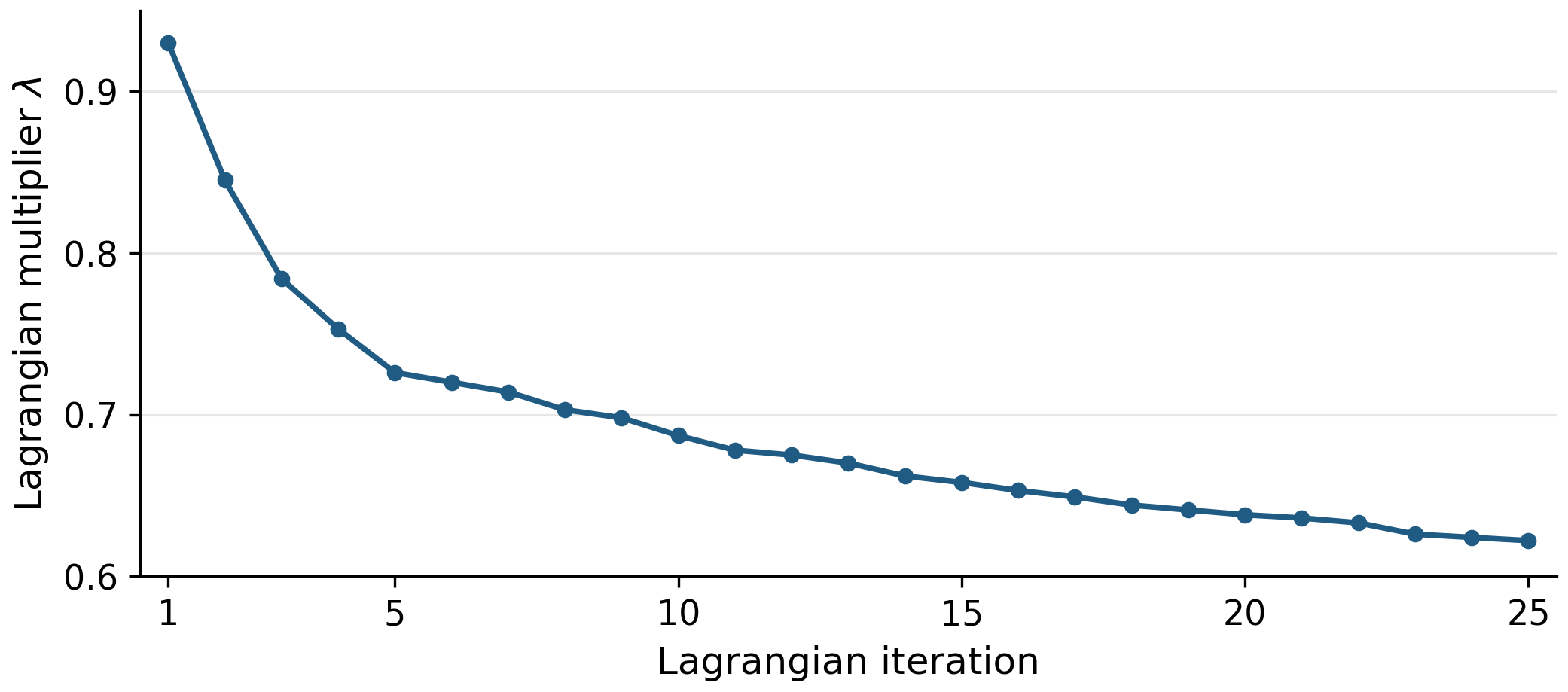}
\caption{California: evolution of the Lagrangian
multiplier $\lambda$ across 25 iterations.}
\label{fig:ca_dual}
\end{figure}

\clearpage
\bibliographystyle{abbrvnat}
\bibliography{references}
\end{document}